\documentclass{article}

\usepackage{arxiv}

\usepackage[utf8]{inputenc} 
\usepackage[T1]{fontenc}    
\usepackage{hyperref}       
\usepackage{url}            
\usepackage{booktabs}       
\usepackage{amsfonts}       
\usepackage{nicefrac}       
\usepackage{microtype}      

\usepackage{graphicx}
\usepackage{natbib}
\usepackage{doi}
\usepackage{xcolor}
\usepackage[table]{xcolor}
\usepackage{multirow}
\usepackage{caption}
\usepackage{subcaption}
\usepackage{pgfplots}
\usepgfplotslibrary{groupplots}
\usepackage{pgfplotstable}
\pgfplotsset{compat=1.18}

\usepackage{amsmath}
\usepackage{comment}

\title{FlowMamba: Efficient and High-Fidelity Packet Attribute Generation for Network Flow Synthesis}

\date{} 					

\author{Maurice Falk \\
	Design, Computer Science, Media\\
	RheinMain University of Applied Sciences\\
	Wiesbaden, Germany \\
	\texttt{firstname.lastname@hs-rm.de} \\
	\And
    Hannes Schwanzer \\
	Design, Computer Science, Media\\
	RheinMain University of Applied Sciences\\
	Wiesbaden, Germany \\
	\texttt{firstname.lastname@student.hs-rm.de} \\
    \And
	Martin Gergeleit \\
	Design, Computer Science, Media\\
	RheinMain University of Applied Sciences\\
	Wiesbaden, Germany \\
	\texttt{firstname.lastname@hs-rm.de} \\
    \And
	Adrian Ulges \\
	Design, Computer Science, Media\\
	RheinMain University of Applied Sciences\\
	Wiesbaden, Germany \\
	\texttt{firstname.lastname@hs-rm.de} \\
	\And
	Alexander Prange \\
	consistec GmbH\\
	Saarbrücken, Germany \\
	\texttt{firstname.lastname@consistec.de} \\
}

\renewcommand{\headeright}{Preprint}
\renewcommand{\undertitle}{arXiv Preprint}
\renewcommand{\shorttitle}{FlowMamba}

\hypersetup{
pdftitle={FlowMamba: Efficient and High-Fidelity Packet Attribute Generation for Network Flow Synthesis},
pdfsubject={cs.NI},
pdfauthor={Maurice Falk, Hannes Schwanzer, Adrian Ulges, Martin Gergeleit, Alexander Prange},
pdfkeywords={data synthesis, generation, state space models, network traffic, packet generation},
}

\begin{document}
\maketitle

\begin{abstract}
    Data-driven methods in networking require traffic data from target networks, which is hardly available due to privacy and security concerns.
    Therefore, recent research has targeted the ML-based synthesis of network traffic that resembles that of the target network.
    Prior work synthesizes flows either in form of packet headers' raw bytes, which is resource-intensive, or by modeling packet attributes, which is limited in accuracy so far.
    To close this gap, we propose \textsc{FlowMamba}, a packet-attribute level traffic generator built on top of the state-space model Mamba2. In contrast to prior traffic generators based on state-space models, \textsc{FlowMamba} operates more efficiently on packet attribute level.
    Also, unlike prior methods, \textsc{FlowMamba} explicitly addresses flag-level TCP state compliance during the generation process.
    Experiments on two networking datasets demonstrate that \textsc{FlowMamba} generates high fidelity flows regarding statistical similarity and flag-level TCP state compliance, while maintaining downstream classification Macro ROC AUC within $0.015$ of the real data on average.
    Moreover, its training time is $8.5\times$ faster and inference time is $7\times$ faster compared to the current state of the art. Finally, in a blind discrimination study, two domain experts annotated our synthetic flows as likely real traffic in $0.63\%$ and $0.49\%$ of cases.
\end{abstract}



\section{Introduction}

The research and development of network traffic tools and algorithms, such as for network traffic monitoring, attack detection, and resource allocation, benefit from realistic and up-to-date data~\cite{survey-ml-flow-classification, survey-datasets}.
Particularly when machine-learning (ML)-based approaches are involved, traffic is required that faithfully models the distribution of the respective target network environment~\cite{cross-domain}.
However, sharing network traffic can become a privacy and security risk, as the captured traces usually contain sensitive information and expose participating network structures.

As a result, the network datasets available to researchers are typically captured in artificial and laboratory settings to research certain aspects.
Examples are datasets for the task of classification of encrypted traffic applications~\cite{iscx-vpn, iscx-tor}, intrusion detection~\cite{iscx-cic-2012, cic-ids-2017}, or a certain type of traffic such as traffic from IoT devices~\cite{cic-iot-2023} or the QUIC protocol~\cite{cesnet-quic-2022}.

Recent research tries to overcome these limitations by generating synthetic network traffic.
ML-based generators learn to reproduce the statistical patterns of traffic they have been trained on, without complex hardware setups or controlled capture environments.
For the synthetic flows to be useful, the generator should
(i) reproduce packet-level behavior of flows, i.e., sizes, timing, directions, and flags, from which most ML features~\cite{survey-ml-flow-classification} are derived;
(ii) be efficient to train and sample from; and
(iii) should not leak sensitive information about the network it was trained on.

Existing (bi-directional) flow generators can be broadly categorized by granularity of either \textit{flow-attribute}, \textit{raw packet byte} or \textit{packet-attribute level}~\cite{survey-generation}, and each satisfies only a subset of these requirements.
\emph{Flow attribute-level} generators produce per-flow aggregated summaries, typically in a format like NetFlow~\cite{rfc3954}, such as the communicating endpoints, packets and byte count, start time, and duration of a flow.
While the data format allows to analyze the behavior \textit{between} flows, it aggregates intra-flow behavior, and thus, the generated flows are not meant for packet-level analysis.
\emph{Raw packet-level} generators synthesize the actual packet bytes of packets up to the transport layer.
By generating every byte, the generated packets can be highly detailed and model even stateful protocol details, such as TCP options.
Especially NetSSM~\cite{netssm}, the current state of the art, has shown to generate TCP-protocol-compliant flows.
At the same time, the downstream utility of the synthetic data, i.e., when using the data for flow classifier training, remains consistent with real traffic.
However, generating packets byte-by-byte~\cite{traffic-gpt, netssm}, or through iterative denoising in diffusion models~\cite{netdiffusion}, is computationally expensive and slow.
Also, including identifiers into the training can make models vulnerable to privacy attacks, while anonymization can lead to a drop in data utility~\cite{privacy}. 

\emph{Packet-attribute-level} generators emit per-packet features, such as the identifiers, packet size, or timestamps.
The generated packet details can cover intra-flow data volume and timing patterns, from which behavioral ML features for flow analysis can be derived.
However, to the best of our knowledge, previous work has neglected flag-level TCP state consistency (handshake, termination, legal transitions), as they either do not generate TCP flags~\cite{netshare} or report at most marginal flag statistics (e.g., flag-count distributions)~\cite{necstgen, aceto}.
But flow feature extraction tools, such as CICFlowMeter~\cite{iscx-tor, iscx-vpn} or Zeek\footnote{\url{https://zeek.org/}} export TCP flag features (e.g., flag counts or connection state), are used to determine flow boundaries, or are characteristic for certain attack traffic (e.g., SYN flood attacks).
Another problem of some packet-attribute generators is that they rely on representations learned from IP addresses or ports~\cite{netshare, ip2vec}, which limits the capability of the generator to known nodes.

We propose \textsc{FlowMamba}, a packet-attribute-level generator that meets all the above requirements of a flow generator:
Inspired by the success of NetSSM~\cite{netssm}, we adopt the Mamba2 architecture~\cite{mamba2} as our backbone, as it can capture long-range dependencies in a flow at linear cost.
Instead of auto-regressive next-token (byte) prediction, one step in \textsc{FlowMamba} encodes the header features of an entire packet into a latent representation, predicts the latent of the next packet, and decodes its header fields from it.
Furthermore, our model does not utilize any endpoint details, such as IP addresses, ports, or other node identities.
This reduces the risk of unwanted privacy violations, such as topology extraction attacks~\cite{privacy}.

Following prior work, we conduct experiments on two network traffic datasets to evaluate the statistical similarity of the generated traffic to real traffic and downstream utility for ML-based flow classification using train-synthetic-test-real (TSTR)\cite{tstr}.
To validate flag-level TCP state compliance, we also perform domain checks, which, to the best of our knowledge, have not been evaluated for packet-attribute generators before.
Finally, we conduct a qualitative evaluation through an expert discrimination study to examine the realism of the generated network flows.
In summary, we make the following contributions:
\begin{itemize}
    \item \textbf{Efficient, Privacy-Preserving Architecture:} We propose \textsc{FlowMamba}, a Mamba2-based packet-attribute flow generator that predicts attributes of the entire packet in latent space. By completely omitting endpoint identifiers during training and generation, our model prevents node-level privacy leakage and generalizes beyond known network topologies.

    \item \textbf{High Fidelity and TCP Compliance:} To the best of our knowledge, we present the first packet-attribute generator that achieves high flag-level TCP state compliance without rule-based enforcement or post-processing. \textsc{FlowMamba} matches state-of-the-art statistical similarity and downstream classification utility (within $0.02$ Macro ROC AUC), while accelerating training by $8.5\times$ and inference by $7\times$ compared to byte-level generator baselines.

    \item \textbf{Qualitative Expert Evaluation:} Beyond standard quantitative metrics and domain checks, we conduct a discrimination study with two network experts. Over $50\%$ of our synthetic flows are rated as realistic, with common reasons for unrealistic flows primarily pointing to difficulties in modeling a flow's teardown sequence--a problem we observe for all sequential generators that we evaluated.
\end{itemize}

Our project code can be found at \url{https://anonymous.4open.science/r/paper-flow-mamba-C7B6/}.

\section{Related Work}

The synthesis of network traffic using ML models has been examined in previous work at different flow granularity (flow-attribute, packet-attribute, and raw packet-level).
In the following, we reference selected works for the packet-attribute and raw packet-level.
With synthetic flow-attribute-level data can be obtained by aggregating packet details of higher granularity synthesis level, we exclude them here and refer to \cite{survey-generation} for a more extensive summary.

\subsection{Packet-attribute Generators}

A range of ML model architectures have been researched for this task, such as Variational Auto-Encoders (VAE)~\cite{vae}, GANs~\cite{gans}, or Transformers/GPT~\cite{gpt}.
While such models have been proposed for generating data of various modalities (predominantly, text and images), this section focuses on their application to the network traffic domain.

\paragraph{VAEs}
VAEs are self-supervised models that learn a continuous, structured latent representation by iteratively compressing and input vector into a probability distribution. From this distribution, a latent vector is sampled and passed through a decoder to reconstruct the original input.
\cite{necstgen} uses a VAE to embed the packets based on certain header fields, and the embedding are clustered. During auto-regressive generation, a transition matrix is used to to determine the next packet cluster to sample from and use the decoder of the VAE to obtain details of the synthetic packet.
\cite{aceto} uses a VAE conditioned on a flow label learn a latent-space representation of packet details of the first 20 flow packets. Synthetic early-flow packets are sampled from the latent space and decoded by the VAE into packet values.

\paragraph{GANs}
The work of \cite{gan-ring} is one of the first that evaluates GANs for network trace generation. They propose data transformation strategies to obtain continuous values required by GANs.
\textit{PAC-GAN}~\cite{pac-gan} use CNNs~\cite{cnn} to encode fields of the IP header into images and use a GAN to generate synthetic data for ICMP, DNS, and Web traffic.
\textit{NetShare}~\cite{netshare} formulated the generation of network traces as flow time-series and achieved superior performance on a range of downstream tasks compared to other GAN and non-GAN approaches.

\paragraph{Transformer / GPT}
While \textit{NetGPT}~\cite{netgpt} primarily proposes a novel pre-training task on hex-values of the raw packet headers, they also evaluate their model for packet-level trace generation.
\textit{TrafficLLM}~\cite{traffic-llm} serialized header fields using their network-domain tokenization to reduce the number of tokens required for representing a packet. Additionally, a LLM is tuned for traffic detection and generation.

\paragraph{Other}
\textit{TraceCodec}~\cite{trace-codec} encodes packets as timed actions, including details such as direction, protocol events, and selected transport cues. A deterministic state-aware compiler then converts these actions back into PCAPs.

An advantage of packet-attribute level generators is that -- compared to raw packet generators -- the training and generation cost is usually lower, as only few packet details are generated.
However, prior work neglects the flag-level TCP state (based on TCP flags) as they either do not generate it or limiting their evaluation to the comparison of flow-level distribution.
To the best of our knowledge, we are the first to present a packet-attribute flow generator, which synthetic flows match the flag-level TCP state compliance of the current (raw packet generator-based) state of the art.
At the same time, our generated flows achieve downstream performance comparable to real PCAPs.

\subsection{Raw Packet-Header Generators}

To obtain more fine-grained synthetic traffic, research has shifted to synthesizing raw network traffic up to the application layer--primarily TCP traffic--but excluding payload (which is commonly encrypted).

\textit{PAC-GPT}~\cite{pac-gpt} is a GPT-3 model is fine-tuned to generate network packets directly from python code using the Scapy\footnote{\url{https://scapy.net/}} library.
\textit{NetDiffusion}~\cite{netdiffusion} augments network traffic by normalizing the network packet header bytes and representing the flow as an image and then using Diffusion to obtain a synthetic flow. During post-processing, the generated packet headers are extended with timestamps from sampled timings from the original data, and invalid packets are repaired using protocol-specific knowledge.
Other works formulate the synthesis as language modeling task.
\textit{TrafficGPT}\cite{traffic-gpt} extends \textit{NetGPT}~\cite{netgpt} to allow the processing of longer sequences of roughly 12k tokens (roughly 128 packets~\cite{netssm}). This enables the model to generate raw traffic of multiple packets. While stated by the authors, TrafficGPT can generate even longer sequences through sliding window generation.
To prevent the generation of \textit{invalid} packets, they guide the sampling process with domain-specific rules.
Similarly to \textit{NetDiffusion}, \textit{NetSSM}~\cite{netssm} also normalize the packet headers but represent the bytes as tokens.
Using the state-space-model Mamba2~\cite{mamba2}, they are the first to synthesize single- and multi-flow traffic and their generated flows are mostly TCP protocol compliant without the need of additional post-processing.

In this work, we employ the Mamba2 backbone for our packet-attribute level generator \textsc{FlowMamba}. We show that its synthetic network flows match the scores of the current state-of-the-art across diverse evaluation tasks, while improving on computational cost and speed.

\section{FlowMamba}
\label{sec:flowmamba}

\begin{figure}[t]
    \centering
    \includegraphics[width=.8\linewidth]{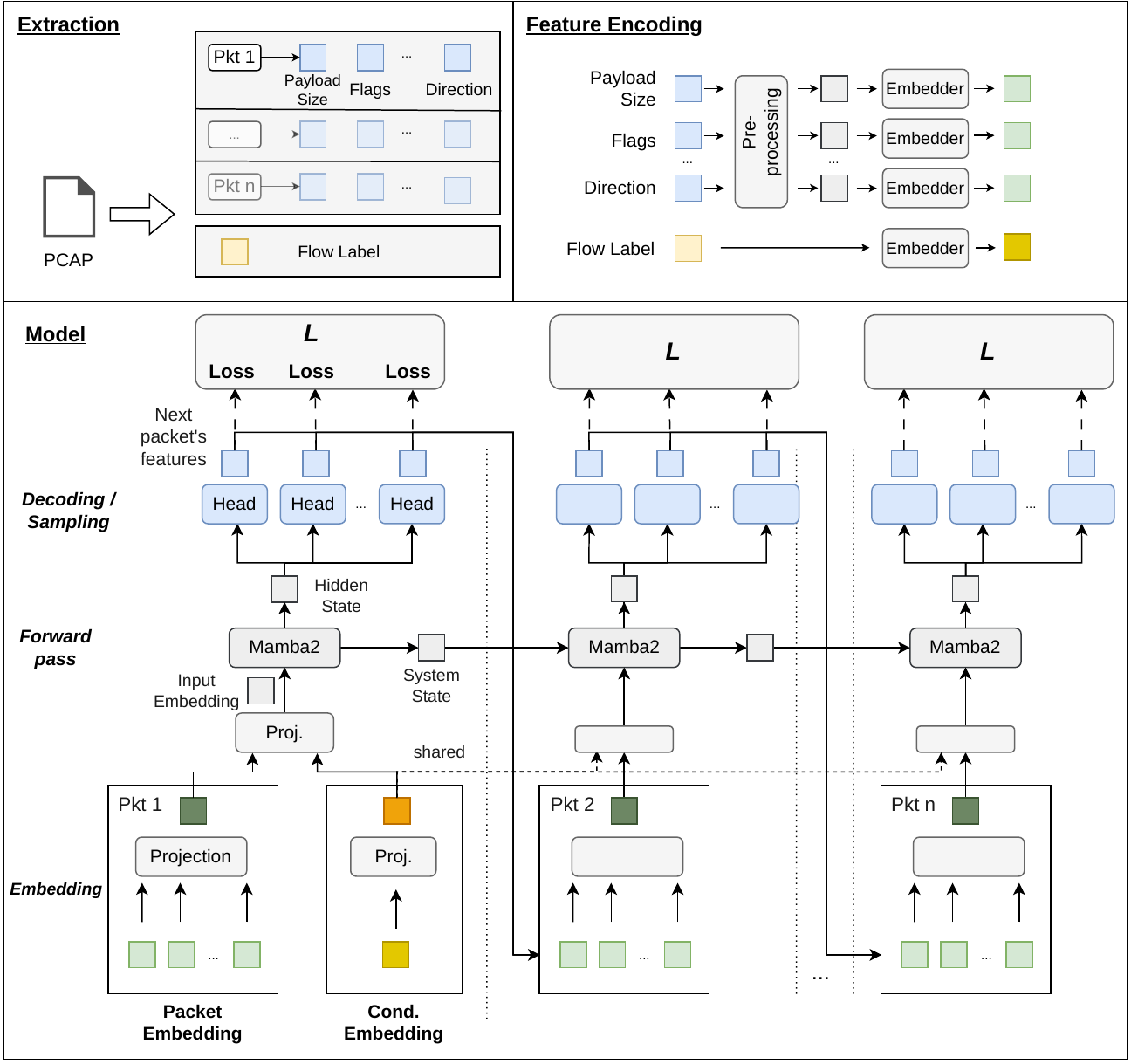}
    \caption{{\bf Overview of the data pipeline and model architecture.} At first, a flow label and packet attributes are extracted from a PCAP (Extraction) and embedded (Feature Encoding). Next, the input embedding is obtained and passed through a Mamba2 backbone. The output hidden state is used by multi-head decoders, which either compute per-feature losses during training or sample the next packet's attributes during inference (Model).}
    \label{fig:architecture}
\end{figure}

We introduce \textsc{FlowMamba}, a generative model for packet-attribute level synthesis of bi-directional network flows (Figure~\ref{fig:architecture}) -- built on the state-space model Mamba2.

A bi-directional TCP flow with $T$ packets is represented as the sequence packets $F = (p_1, \ldots, p_T$), where each packet $p_t = (x_{t,1}, \ldots, x_{t,d})$ comprises $d$ attributes (or features).
In training flows, these features are derived from packet headers and flow metadata (Section \ref{subsec:flowmamba:data}).
Following prior work~\cite{netssm,netdiffusion}, each flow is associated with a flow class $c$ describing its application or service (e.g., SSH), to condition the generation.
Adopting the inference setup of \textsc{NetSSM}~\cite{netssm}, \textsc{FlowMamba} starts the generation from a flow label $c$, a target packet count $T$, and an initial seed packet.
In contrast, to not leak sensitive information, we exclude endpoint details of the communicating nodes, and instead provide a number of payload bytes that should be generated (Section~\ref{subsec:privacy}).

\subsection{Data}
\label{subsec:flowmamba:data}

We split a given PCAP into bi-directional flows based on the 5-tuple (source/destination IP, source/destination port, transport protocol).
As our work focuses specifically on modeling TCP flow behavior, we discard non-TCP flows; other flow categories (e.g., UDP), however, can be synthesized using the same setup.
To further split flows into individual sessions, we use the TCP handshake and termination (FIN/RST) and apply an idle timeout of 120 seconds without an exchanged packet.
If a handshake is observed in the flow, the initializing side is designated as the \emph{client} and the other side as the server.
Otherwise, the client is determined by the higher port number.
Depending on the dataset, we perform additional filtering of flows and packets, which we describe further in Section \ref{subsec:exp:datasets}.

\paragraph{Packet Features.}
For each packet, we obtain categorical and numerical features, either directly from the packet headers (e.g., TCP flags, payload size), or derived from the flow context (e.g., the inter-arrival time (IAT) between two packets).
The following features are extracted: \textit{inter-arrival time} (in ms), \textit{payload size}, \textit{TCP flags} (categorical with one class for each combination, e.g., SYN, SYN-ACK), \textit{direction} (binary), \textit{remaining packets}, and \textit{remaining payload}. The last two features are used to give the model additional context about its position within the flow.
To account for heavy-tailed distributions, a log transformation $\tilde{x}_{t, i} = \log(1 + x_{t,i})$ is applied to numerical features.

\paragraph{Flow Labels.}
A flow label $c$ describe the traffic category the flow belongs to (e.g., email traffic, file upload) and is used for conditioning of the generation.
For our experiments we annotate flows using deep packet inspection to determine their application protocol (e.g., HTTP, SSH).

\subsection{Model Architecture}
\label{subsec:flowmamba:architecture}

At each timestep $t$ the model consumes the features of packet $p_t$ alongside the flow class $c$ and predicts the next packet $p_{t+1}$'s features.
As illustrated in Figure \ref{fig:architecture}, this involves three stages:
(1) an {\bf embedder} maps $p_t$ and $c$ into an input embedding $u_t \in \mathbb{R}^D$;
(2) a {\bf backbone} of Mamba2 layers models temporal dependencies across the flow to output a hidden state $h_t$; and
(3) a multi-head {\bf decoder} predicts the feature distributions of $p_{t+1}$ from $h_t$.

\subsubsection{Input Embedding}
\label{subsubsec:embedding}

The input embedding $u_t \in \mathbb{R}$ is built from two parts: (1) a {\bf packet embedding} of the current packet $p_t$, and (2) a static {\bf conditioning embedding} from the flow class.
Categorical features and the static flow class $c$ are mapped to dense vectors via learned lookup tables.
Note that $c$ is constant across timestamps.
Each log-transformed numerical feature is embedded via either a linear layer or shallow two-layer MLP. A detailed overview is given in Appendix~\ref{appendix:hyperparams-fm}.
Finally, all packet embeddings are concatenated, linearly projected into a packet embedding $e_t^{\text{pkt}} \in \mathbb{R}^D$, and linearly combined with the flow class embedding $e^c \in \mathbb{R}^D$ to obtain $u_t$.

\subsubsection{Backbone}
\label{subsubsec:backbone}
The backbone models the temporal dependencies across the packets of the flow.
Prior work~\cite{netssm} has demonstrated the effectiveness of state-space-models -- specifically the Mamba2 architecture -- for network traffic generation.
Unlike Transformers, whose complexity scales quadratically with sequence length, state-space models like Mamba2 scale linearly during both training and inference.
This makes it practical to process long network flows comprising of thousands of packets.
To the best of our knowledge, we are the first to apply Mamba2 to packet-attribute-level flow synthesis.

For our backbone, we stack $L=4$ layers of Mamba2 blocks with LayerNorm~\cite{layer-norm}.
We pass the input embedding $u_t$ to the backbone, yielding the hidden state $h_t \in \mathbb{R}^D$ and updating the backbone's system state.

\subsubsection{Decoding}
\label{subsubsec:decoding}
In the last step, $h_t$ is passed to the decoder to obtain the next packet's features.
Specifically, the decoder uses separate feature-specific heads $g_j(h_t)$ to predict the distribution parameters $\theta_{t+1,j}$ for each feature $j \in \{1,\dots,d\}$, such that $P(p_{t+1} \mid p_{1:t}, c) = \prod_{j=1}^{d} P(x_{t+1,j} \mid \theta_{t+1,j})$.
Note that the features are decoded conditionally independent.
The specific architecture of head $g_j$ depends on the feature, as summarized in Table \ref{tab:features}.

Categorical features (\textit{TCP flags}, \textit{direction}) are decoded using MLP that predict class probabilities.
\textit{Payload size} and \textit{IAT} are modeled using Mixture Density Networks (MDN)~\cite{mdn}.
Specifically for the payload sizes, we employ a zero-inflated MDN to explicitly model zero-byte packets (e.g., pure ACK packets).
To ensure that generated values always lie within the valid range, each component is defined as a Gaussian in an unconstrained latent space that is mapped onto this interval by a scaled sigmoid function, i.e., a (scaled) logit-normal distribution.

Finally, remaining packets and payload are predicted using single-output MLPs.
In contrast to the other features, these values are updated deterministically during generation rather than sampled.
However, we found that regularizing on their prediction in training positively influences the generation capability of our model, specifically to determine the packet sizes and start of the termination sequence.

\begin{table}
    \centering
    \caption{Overview of \textsc{FlowMamba}'s decoders. MDN: Mixture Density Network, NLL: Negative Log Likelihood, (B)CE: (Binary) Cross Entropy Loss, Huber: Huber Loss~\cite{huber-loss}}
    \label{tab:features}
    \begin{tabular}{@{}llll@{}}
\toprule
\multicolumn{1}{c}{\textsc{Feature}} &
  \multicolumn{1}{c}{\textsc{Type}} &
  \multicolumn{1}{c}{\textsc{Decoder}} &
  \multicolumn{1}{c}{\textsc{Loss Function}} \\ \midrule
TCP Flags         & categorical & MLP (multi-class)       & CE    \\
Direction         & categorical & MLP (binary)            & BCE   \\
Payload Size      & integer    & Zero-Inflated MDN       & NLL \\
IAT (in ms)              & integer   & MDN & NLL \\
Remaining Packets & integer    & MLP                     & Huber \\
Remaining Payload & integer   & MLP                     & Huber \\ \bottomrule
\end{tabular}%
\end{table}


\textbf{Training.}
The embedding modules, backbone, and decoders are trained jointly complete flows. 
We use teacher-forcing, i.e., feeding ground-truth packets $p_t$ at each step rather than previous predictions.
The loss is computed as the unweighted sum of the different decoding head's loss functions~\ref{tab:features}.
While the individual losses have different scales, we found that weighting them, for example by its task uncertainty~\cite{uncertainty-loss-weighting}, did not improve performance.

\textbf{Generation.}
At inference time, flows are generated auto-regressively by feeding each predicted packet $p_t$ back as input for $p_{t+1}$.
To start the generation, the target flow class $c$, initial \textit{remaining packets} and \textit{remaining payload} (sampled from real data or an upstream flow-level generator), and attributes of an initial packet $p_0$ (typically a standard client TCP SYN packet) are provided.

At the end of each step, \textit{TCP flags} and \textit{direction} are decoded by taking the most probable class. 
\textit{IAT} and \textit{payload size} are sampled from their predicted Gaussian mixtures. For \textit{payload size}, we additionally sample the zero-payload probability.
Finally, \textit{remaining packets} and \textit{remaining payload} are deterministically decremented by $1$ and the newly sampled payload size, respectively.

\subsection{Privacy Discussion}
\label{subsec:privacy}
A primary use case of flow generators is enabling data sharing while minimizing the risk of leaking sensitive information.
However, sharing or accidentally leaking the generative model itself poses privacy risks; for instance, models trained on IP addresses and ports are vulnerable to privacy attacks, such as extracting the underlying training network's topology~\cite{privacy}.
By design, the \textsc{FlowMamba} architecture mitigates these model-level risks by minimizing its reliance on sensitive attributes.
First, our model completely excludes endpoint identifiers.
Additional experiments encoding endpoint details into the conditional embedding (Appendix~\ref{appendix:exp:node-rep}) confirm that omitting them does not lead to a drop in performance.
Simultaneously, \textsc{FlowMamba} preserves the flexibility to generate traffic for unseen endpoints.
Second, while flow statistics like packet counts and payload sizes could also be considered sensitive, they are common features for training downstream applications~\cite{survey-ml-flow-classification}.
As \textsc{FlowMamba} requires these metrics to be supplied as conditioning inputs at generation time, it further reduces the risk of a leaked model.

\section{Experiments}

In this section, flow synthesis with \textsc{FlowMamba} is evaluated based on its generated network traffic.
Following prior work~\cite{netssm, netshare, netdiffusion}, we conduct evaluations along multiple dimensions:
statistical similarity to real network traffic (Section~\ref{subsec:exp:statistics}),
flag-level TCP state compliance based on domain checks (Section~\ref{subsec:exp:domain-checks}),
and data utility based on downstream task performance (Section~\ref{subsec:exp:tstr}).
Additionally, we perform a qualitative evaluation on the realism of synthetic flows based on our \textit{Expert Discrimination Test} (Section~\ref{subsec:exp:disc}).
Finally, we analyze the computational cost of the generators (Section \ref{subsec:exp:compute}).

\subsection{Setup}
\label{subsec:exp:setup}

Next we describe the datasets and preprocessing used for our experiments, followed by a description of the baseline against which we compare \textsc{FlowMamba}, and then detail the hyperparameters of the models.

\subsubsection{Datasets}
\label{subsec:exp:datasets}

We evaluate \textsc{FlowMamba} and the baselines on network captures from two public datasets, \textit{ISCX-VPN-2016} (non-VPN part) and \textit{CIC-IDS-2017} (only Monday traffic, benign), which are widely used in network traffic analysis.
Note that only their TCP flows are used. A more detailed description of the datasets is given in Appendix~\ref{appendix:datasets}.

\paragraph{Preprocessing}
Each dataset is preprocessed into bi-directional flows (PCAPs) and annotated using the pipeline described in Section \ref{subsec:flowmamba:data}.
We filter flows of flow classes with less than 50 representatives to give the generator enough examples to pick up class-specific behavior.
Additionally, we discard all flows with less than 5 packets, and flows that only contain SYN / SYN-ACK packets, as we expect them to only add unwanted noise to our training.
For \textit{ISCX-VPN} and \textit{CIC-IDS-2017}, $3{,}577$ and $121{,}771$ flows remain, respectively.
We put aside $20\%$ of flows as test split for our downstream evaluation and split the remaining flows into $80\%$ for training. The remaining $20\%$ are used as validation set for our model development.
The exact numbers are also reported in Appendix~\ref{appendix:datasets}.

\subsubsection{Baselines}
We compare the traffic synthesized by \textsc{FlowMamba} with both packet-attribute-level generators (Bayesian Network (BN)~\cite{bayesian-networks}, \textsc{NetShare}~\cite{netshare}) and raw packet generators \textsc{Net- Diffusion} \cite{netdiffusion}, NetSSM~\cite{netssm}).
For each, we train new models on our data.

\paragraph{Bayesian Network}
We use a Bayesian network to autoregressively generate packet-attribute-level traces from the same input data as \textsc{FlowMamba}.
The model predicts the next packet's attributes conditioned on the previous packet's attributes, the flow features, and the number of remaining packet and bytes.
Numerical features are discretized, and numerical packet attributes are sampled from the corresponding bins during generation.
The network is trained on consecutive packet pairs.
During inference, the generation is started from a seed packet, which provides the flow label as well as the number of packets and bytes to generate.
Generation ends if the specified number of packets has been generated or the maximum sequence length is met.

\paragraph{NetShare}
\textsc{NetShare} is a GAN-based generator of packet-attribute-level traces.
In comparison to prior GAN-based approaches, \textsc{NetShare} formulates header synthesis as a time-series generation task, allowing it to capture dependencies between packets.
While the model has been employed as baseline in previous works~\cite{netssm, netdiffusion}, it does not generate TCP flags and is trained on unidirectional chunks of packets.
To obtain comparable data to our setting, we merge our bi-directional flows to train \textsc{NetShare} for training/generation, and process the generated traffic as described before (Section~\ref{subsec:flowmamba:data}).
However, we found most of the synthetic flows for \textit{ISCX-VPN} contained only a single packet, as the time between the packets was outside the timeout window.
Thus, we only report scores for the model in the statistical evaluation.

\paragraph{NetDiffusion}
\textsc{NetDiffusion} is a diffusion-based model synthesizing flows on the bit-level.
Each packet is converted into a normalized, fixed-length bit-level representation.
The packet representations are stacked into a matrix, forming a image-like representation used for training and generation of a diffusion model.
As generated bits may violate protocol semantics, a rule-based post-processing step is applied, before converting the output to PCAP files.

\paragraph{NetSSM}
\textsc{NetSSM} is an auto-regressive byte-level traffic generator.
They utilize the same preprocessing step as \textsc{NetDiffusion} to obtain a normalized representation of packet data and tokenize its bytes.
A flow sequence is represented by tokens, starting with a conditioning flow label, followed by the token of the packets and a separation token between each packet.
The model architecture itself consists of a Mamba2 backbone (similarly to \textsc{FlowMamba}), and a language modeling head to predict the next byte/token of the packet.

We observed that some generators to output non-TCP packets and flows that could not be parsed. In that case, we discard the respective packet/flow during evaluation.

\subsubsection{Hyperparameters}
\label{subsubsec:hyperparams}
We conducted a hyperparameter sweep to obtain good values for all components of \textsc{FlowMamba}.
\textsc{FlowMamba} is trained for up to $100$ epochs using the AdamW~\cite{adamw} optimizer with a learning rate of $5e\text{-}4$, weight decay of $1e\text{-}5$, and a linear learning rate scheduler with a warm-up ratio of $0.1$ of the total epochs. We use a batch size of 64 and gradient clipping value of 1.0. More hyperparameters are described in Appendix~\ref{appendix:hyperparams-fm}.
To mitigate overfitting, we calculate the loss on the validation split after every $5$ epoch and select the checkpoint with the lowest loss.
For our baselines, where reported, we used the hyperparameters reported in their original papers or public implementation. We report further details in Appendix~\ref{appendix:hyperparams-rw}.

For a fair comparison with the baselines, we truncate all flows to a maximum length of $775$ packets, which corresponds to the number of packets obtained from the data preparation script of \textsc{NetSSM} ($100.000$ tokens) for a single forward-pass.
All experiments were conducted using a NVIDIA RTX A6000 (48 GB) GPU.
For each dataset, we train $5$ instances with different seeds, for a total of $10$ instances per model.
The only exception is \textsc{NetDiffusion}, where we only performed $3$ runs for textit{CIC-IDS-2017}, due to $9+$ days generation time.
For all results, we report the mean and standard deviation across the different seeds.

\subsection{Statistical Evaluation}
\label{subsec:exp:statistics}

Intuitively, synthetic network traffic should have similar attribute distributions as observed in the real network, for example, the amount of data exchanged.
We measure statistical similarity of flow and packet attributes on two levels: For all packets across all flows, we extract the values for payload size, IATs, TCP flags, and direction. The distribution across all packets are evaluated.

Statistical similarity is reported by the \textit{Jensen-Shannon Divergence} (JSD) and \textit{Earth Mover's Distance} (EMD) to the real traffic.
JSD quantifies how well the distribution shape is reproduced by comparing binned distributions point-by-point; because it only compares individual bin sizes, it is sensitive to subtle value shifts, penalizing a value slightly outside its true bin just as heavily as one far away.
Complementarily, EMD captures magnitude of deviations by measuring the horizontal distance mass must be moved to match the real distribution.
For better comparability, we normalize JSD and EMD between $[0, 1]$ using a log base of 2 for JSD and divide EMD by the standard deviation of its values.
For both metrics, a lower score corresponds to better overlap with the real distributions.

For {\it payload size}, we utilize two binning strategies:
First, for computing the JSD for smaller packets from $0$ to $1460$ (MSS) bytes use integer-sized bins, reported as JSD $\le 1460$.
Second, as the datasets contain packets with larger payload sizes (likely due to capturing artifacts), we report JSD for packets from $1460$ to the maximum observed payload size as JSD $> 1460$.
The latter uses doubling sized bins from $1460$ to the maximum size.
For computing JSD of \textit{IAT} distributions we use a $0$-bin plus $100$ log-sized bins, up to the timeout value ($120{,}000$ ms).
\textit{TCP flags} are treated as categorical, where each observed bit combination in the real dataset is treated as a separate class (e.g., SYN, SYN-ACK).
Thus, we only report JSD and the percentage of flag combinations outside the real classes.
For the \textit{direction} (binary), we simply report the ratio of packets sent by the client to the server, where roles are determined by the handshake. If no handshake is observed, the server is determined by the lower port number.

Specifically, for \textsc{NetSSM}, we observed that some generated PCAPs contain more than 2 endpoints despite training on bi-directional flows.
In this case, we tried to infer the direction based on partial matching of IPs or ports with the seed packet.
We skipped packets that could not be matched with any endpoint, which occurred in $12\%$ of flows in \textit{ISCX-VPN} and $<1\%$ of \textit{CIC-IDS-2017}.

\begin{table}[h]
\centering
\caption{{\bf Statistical evaluation of packet-level attributes.} Values closer to $0$ correspond to a higher similarity between distributions of real and synthetic flows.}
\resizebox{\textwidth}{!}{
    \begin{tabular}{@{}lrrrrrrrr@{}}
\toprule
\multicolumn{1}{c}{\multirow{2}{*}{\textbf{Model}}} &
  \multicolumn{3}{c}{\textbf{Payload Size}} &
  \multicolumn{2}{c}{\textbf{IAT}} &
  \multicolumn{2}{c}{\textbf{Flags}} &
  \multicolumn{1}{c}{\textbf{Direction}} \\ \cmidrule(lr){2-4} \cmidrule(lr){5-6} \cmidrule(lr){7-8} \cmidrule(l){9-9} 
\multicolumn{1}{c}{} &
  \multicolumn{1}{c}{\textbf{JSD ($\le 1460$)}} &
  \multicolumn{1}{c}{\textbf{JSD ($> 1460$)}} &
  \multicolumn{1}{c}{\textbf{EMD}} &
  \multicolumn{1}{c}{\textbf{JSD}} &
  \multicolumn{1}{c}{\textbf{EMD}} &
  \multicolumn{1}{c}{\textbf{JSD}} &
  \multicolumn{1}{c}{\textbf{Unseen \%}} &
  \multicolumn{1}{c}{\textbf{$\Delta$} ($\text{synt} - \text{real}$)} \\ \midrule
\textbf{ISCX-VPN} \\ \midrule
\textsc{BN}           & 0.30 ± 0.00 & 0.07 ± 0.00 & 0.08 ± 0.00 & 0.71 ± 0.00 & 0.72 ± 0.00 & 0.33 ± 0.00 & \textbf{0.00 ± 0.00} & 0.06 ± 0.00 \\
\textsc{NetShare}     & 0.84 ± 0.02 & 0.31 ± 0.08 & 0.06 ± 0.01 & -- & -- & -- & -- & -- \\
\textsc{NetDiffusion} & 0.50 ± 0.03 & 0.18 ± 0.06 & 0.30 ± 0.07 & -- & -- & 0.08 ± 0.02 & 83.38 ± 4.09 & 0.03 ± 0.01 \\
\textsc{NetSSM}       & \textbf{0.05 ± 0.01} & 0.12 ± 0.10 & 0.03 ± 0.01 & -- & -- & 0.03 ± 0.01 & 0.15 ± 0.05 & -0.03 ± 0.14 \\
\textsc{FlowMamba}    & 0.22 ± 0.01 & {\bf 0.04 ± 0.02} & \textbf{0.01 ± 0.00} & \textbf{0.06 ± 0.01} & \textbf{0.01 ± 0.00} & \textbf{0.00 ± 0.00} & \textbf{0.00 ± 0.00} & \textbf{0.02 ± 0.02} \\ \midrule

\textbf{CIC-IDS-2017} \\ \midrule
\textsc{BN}           & 0.22 ± 0.00 & 0.17 ± 0.00 & 0.03 ± 0.00 & 0.73 ± 0.00 & 0.61 ± 0.00 & 0.06 ± 0.00 & \textbf{0.00 ± 0.00} & \textbf{0.01 ± 0.00} \\
\textsc{NetShare}     & 0.69 ± 0.00 & 0.29 ± 0.03 & 0.12 ± 0.00 & -- & -- & -- & -- & -- \\
\textsc{NetDiffusion} & 0.51 ± 0.02 & 0.30 ± 0.05 & 0.41 ± 0.05 & -- & -- & 0.11 ± 0.02 & 52.66 ± 10.46 & -0.04 ± 0.02 \\
\textsc{NetSSM}       & \textbf{0.05 ± 0.00} & \textbf{0.04 ± 0.01} & 0.10 ± 0.00 & -- & -- & 0.08 ± 0.00 & 0.25 ± 0.01 & \textbf{-0.01 ± 0.00} \\
\textsc{FlowMamba}    & 0.17 ± 0.01 & 0.10 ± 0.02 & \textbf{0.01 ± 0.00} & \textbf{0.06 ± 0.04} & \textbf{0.02 ± 0.01} & \textbf{0.00 ± 0.00} & \textbf{0.00 ± 0.00} & -0.03 ± 0.01 \\ \bottomrule
\end{tabular}%
    \label{tab:eval:statistics:packet-level}
}
\end{table}

\paragraph{Results.} 
We report the packet-level evaluation scores in Table \ref{tab:eval:statistics:packet-level}.
{\bf Payload Size}: For JSD $\le 1460$ we found that \textsc{NetSSM} achieves significantly better scores ($0.05$) compared to the other generators ($\ge 0.17$).
Due to the use of integer-sized bins and JSD's sensitivity to subtle value shifts, an explanation is that \textsc{NetSSM} predicts sizes as explicit tokens, whereas \textsc{FlowMamba} and \textsc{BN} predict a distribution or bins to sample from.
For bin sizes (JSD $>1460$), \textsc{FlowMamba} and \textsc{BN} perform best on the \textit{ISCX-VPN}, and \textsc{FlowMamba} and \textsc{NetSSM} on the \textit{CIC-IDS-2017} dataset.
\textsc{FlowMamba}'s EMD scores ($0.01$) confirm that the overall shape of its payload size distribution is close to the real distributions.
Both \textsc{NetShare} and \textsc{NetDiffusion} show a lower overlap with the real traffic compared to the other generators, while the overall distribution shape (EMD) of \textsc{NetShare} is closer to the actual distribution.
{\bf IAT}: Only \textsc{FlowMamba} closely matches the original distribution.
{\bf Flags}: \textsc{FlowMamba} shows the highest overlap with the original distribution ($0.00$ compared to $0.08$ for \textsc{NetSSM} and $0.09$ for \textsc{BN}). While \textsc{FlowMamba} and \textsc{BN} can only generate TCP flag combinations present during training, \textsc{NetSSM} almost never generates \textit{unknown} flag combinations, and the majority of \textsc{NetDiffusion}'s include other flag combinations.
{\bf Direction}: Here, all evaluated generators closely match the original distribution.

Overall, \textsc{FlowMamba} and \textsc{NetSSM} demonstrate that their generated flows match the real traffic distribution the best. Due to the architecture of \textsc{FlowMamba}, it has a deficit in generating exact payload sizes.

\subsection{Flag-level TCP State Compliance}
\label{subsec:exp:domain-checks}

To evaluate whether the generator learns to represent stateful patterns of TCP flows, such as the handshake and termination sequences, we evaluate the flows based on heuristic rules:
\begin{itemize}
    \item {\bf No conflicting flags}: No packet contains flag combinations that are invalid or abnormal (e.g. TCP Xmas).
    \item {\bf Valid handshake}: The flow includes a TCP three-way handshake (\textit{SYN}, \textit{SYN-ACK}, \textit{ACK}).
    \item {\bf No handshake out of order}: The handshake order is not interrupted by e.g. retransmissions, incorrect flag order.
    \item {\bf No data before handshake}: No data packet is sent before the handshake is established.
    \item {\bf No SYN after handshake}: No packet with a SYN flag is sent after the handshake is established.
    \item {\bf Graceful termination}: Both sides have sent a packet with FIN flag that has been ACK'ed by the other side.
    \item {\bf Terminated}: The flow has been terminated by either a graceful termination sequence or by a RST packet of either side.
    \item {\bf No duplicate FIN}: Neither side has sent more than one FIN packet.
    \item {\bf No data after own FIN}: After a FIN packet is sent, no further data packet is sent by the same side.
    \item {\bf No packet after own RST}: After a RST packet is sent, no further packet is sent by the same side.
\end{itemize}
Note that not all rules are always satisfied by the real traffic.
For example, a handshake can be missing when the capture has started in the middle of a flow.
For each rule, we determine whether a flow follows the rule and report the accuracy across all flows (Table~\ref{tab:domain-checks}).

\begin{table}[t]
\centering
\caption{{\bf Accuracy of TCP domain checks for real traffic and difference between real and synthetic traffic.} {\bf Bold} cells mark the scores closest to the real distribution. For most rules, the accuracy of \textsc{FlowMamba} is equal or almost equal to the real traffic.
Many runs show a discrepancy to real flows in teardown checks.}
\label{tab:domain-checks}
\resizebox{.9\textwidth}{!}{%
    \begin{tabular}{lrrrrr}
\toprule
\multicolumn{1}{c}{\multirow{2}{*}{\textbf{Rule}}} &
  \multicolumn{1}{c}{\multirow{2}{*}{\textbf{Real}}} &
  \multicolumn{4}{c}{\textbf{Model} ($\Delta$ real - synt)} \\ \cmidrule(l){3-6} 
 &
  \multicolumn{1}{c}{} &
  \multicolumn{1}{c}{\textbf{\textsc{BN}}} &
  \multicolumn{1}{c}{\textbf{\textsc{NetDiffusion}}} &
  \multicolumn{1}{c}{\textbf{\textsc{NetSSM}}} &
  \multicolumn{1}{c}{\textbf{\textsc{FlowMamba}}} \\ \midrule
{\bf ISCX-VPN}  \\ \midrule
\rowcolor{gray!15}  
No conflicting flags      & 1.00 & \textbf{0.00 ± 0.00} & -0.67 ± 0.09 & -0.03 ± 0.01 & \textbf{0.00 ± 0.00} \\
Valid handshake           & 0.76 & -0.29 ± 0.01 & -0.29 ± 0.02 & -0.01 ± 0.00 & \textbf{0.00 ± 0.00} \\
\rowcolor{gray!15}
No handshake out of order & 1.00 & -0.18 ± 0.0 & -0.46 ± 0.03 & -0.01 ± 0.00 & \textbf{0.00 ± 0.00} \\
No data before handshake  & 0.76 & -0.12 ± 0.01 & -0.19 ± 0.05 & \textbf{0.00 ± 0.00} & \textbf{0.00 ± 0.00} \\
\rowcolor{gray!15}
No SYN after handshake    & 0.99 & -0.19 ± 0.01 & -0.09 ± 0.01 & \textbf{0.00 ± 0.01} & \textbf{0.00 ± 0.00} \\
Graceful termination      & 0.51 & -0.47 ± 0.00 & -0.48 ± 0.01 & \textbf{-0.16 ± 0.02} & -0.27 ± 0.04 \\
\rowcolor{gray!15}
Terminated                & 0.74 & 0.16 ± 0.01 & \textbf{0.00 ± 0.10} & -0.20 ± 0.02 & -0.24 ± 0.04 \\
No duplicate FIN          & 0.98 & -0.18 ± 0.01 & \textbf{-0.11 ± 0.02} & -0.15 ± 0.01 & \textbf{-0.11 ± 0.03} \\
\rowcolor{gray!15}
No data after own FIN     & 0.99 & -0.21 ± 0.01 & -0.10 ± 0.02 & -0.13 ± 0.02 & \textbf{-0.03 ± 0.01} \\
No packet after own RST     & 0.98 & -0.76 ± 0.01 & -0.50 ± 0.11 & -0.05 ± 0.01 & \textbf{-0.02 ± 0.01} \\ \midrule

{\bf CIC-IDS-2017}
\\ \midrule
\rowcolor{gray!15}  
No conflicting flags      & 1.00 & {\bf 0.00 ± 0.00} & -0.63 ± 0.06 & -0.01 ± 0.01 & {\bf 0.00 ± 0.00} \\
Valid handshake           & 0.98 & -0.02 ± 0.00 & -0.48 ± 0.01 & {\bf 0.00 ± 0.02} & 0.01 ± 0.00 \\
\rowcolor{gray!15}
No handshake out of order & 0.99 & -0.02 ± 0.00 & -0.47 ± 0.01 & {\bf 0.00 ± 0.02} & 0.01 ± 0.00 \\
No data before handshake  & 0.98 & -0.01 ± 0.00 & -0.45 ± 0.01 & \textbf{0.00 ± 0.01} & 0.01 ± 0.00 \\
\rowcolor{gray!15}
No SYN after handshake    & 0.99 & -0.21 ± 0.00 & -0.08 ± 0.01 & -0.01 ± 0.01 & \textbf{0.00 ± 0.00} \\
Graceful termination      & 0.69 & -0.52 ± 0.00 & -0.63 ± 0.00 & -0.38 ± 0.03 & \textbf{-0.29 ± 0.03} \\
\rowcolor{gray!15}
Terminated                & 0.98 & -0.22 ± 0.00 & \textbf{-0.19 ± 0.04} & -0.27 ± 0.01 & -0.21 ± 0.06 \\
No duplicate FIN          & 0.90 & -0.20 ± 0.00 & -0.08 ± 0.00 & -0.11 ± 0.01 & \textbf{0.00 ± 0.02} \\
\rowcolor{gray!15}
No data after own FIN     & 1.00 & -0.15 ± 0.00 & -0.20 ± 0.02 & -0.08 ± 0.01 & \textbf{-0.03 ± 0.00} \\
No packet after own RST     & 1.00 & -0.44 ± 0.00 & -0.60 ± 0.07 & -0.15 ± 0.00 & \textbf{-0.04 ± 0.01} \\ \bottomrule
\end{tabular}%
}
\end{table}

\paragraph{Flag Validity and Handshake.}
Both \textsc{FlowMamba} and \textsc{NetSSM} reliably model the TCP handshake.
On both datasets, they match the real distribution for \textit{Valid handshake}, \textit{No handshake out of order}, and \textit{No data before handshake} with differences around $0$ to $\pm 0.01$.
For \textit{No conflicting flags}, \textsc{NetSSM}'s flows show a slightl deviation on the \textit{ISCX-VPN} ($-0.03$) and $-0.01$ on the \textit{CIC-IDS-2017} dataset.
\textsc{BN} exactly matches the real distribution across these rules on the \textit{CIC-IDS-2017} dataset, while struggling on the \textit{ISCX-VPN} dataset (\textit{Valid handshake} $-0.29$, \textit{No handshake out of order} $-0.18$) and frequently puts SYN packets later in the flow (\textit{No SYN after handshake} $-0.19$). Flows generated by \textsc{NetDiffusion} severely struggle with the handshake (\textit{Valid handshake}: $-0.29$ / $-0.48$) and most flows have conflicting flags ($-0.67$ / $-0.63$), despite heuristic correction.

\paragraph{Connection Teardown.}
The flow termination (\textit{Graceful termination}, \textit{Terminated}) poses the most challenging aspect for all sequential models evaluated.
This can be explained by the variance in flow lengths: after every packet, the generator needs to decide whether to initiate a termination sequence, which consists of multiple steps. In contrast to the handshake, which primarily consists of the first 3 packets, the position of the termination varies.
Out of the sequential models, \textsc{NetSSM} performs best on the \textit{ISCX-VPN} dataset for \textit{Graceful termination} ($-0.16$) and \textsc{BN} for \textit{Terminated} ($0.16$), while \textsc{FlowMamba} shows the best results on the \textit{CIC-IDS-2017} dataset ($-0.29$ and $-0.21$).
While \textsc{NetDiffusion}'s flows overall match the \textit{Terminated} distribution of the real data on \textit{ISCX-VPN}, its rather high standard deviation ($\pm 0.10$) and scores on \textit{CIC-IDS-2017} do not show a constant advantage over the other models.
Also, only a small number of \textsc{NetDiffusion}'s generated flows terminate gracefully.
Overall, a gap to the real distribution remains and pose an open area for future work.

\paragraph{After-Teardown Integrity.}
\textsc{FlowMamba} outperforms other baseline across both datasets for all rules (\textit{No duplicate FIN}, \textit{No data after own FIN}, and \textit{No packet after own RST}).
Notably, \textsc{BN} and \textsc{NetDiffusion} continue to generate packets after a reset ($-0.76$ / $-0.50$ for \textit{ISCX-VPN} and $-0.44$ / $-0.60$ for \textit{CIC-IDS-2017}), whereas it only happens rarely to \textsc{FlowMamba} ($-0.02$ and $-0.04$).
For \textit{No data after own FIN}, \textsc{FlowMamba} is similarly close to the real distribution ($-0.03$), outperforming \textsc{NetSSM} ($-0.13$ and $-0.08$) and \textsc{BN} ($-0.21$ and $-0.15$).
While \textsc{FlowMamba} exactly matches the real distribution for \textit{No duplicate FIN} on the \textit{CIC-IDS-2017} dataset, it struggles on the \textit{ISCX-VPN} dataset ($-0.11$) and matches \textsc{NetSSM}'s score.

In summary, except for rules regarding the teardown sequence of a flow, \textsc{FlowMamba} either outperforms all baseline or matches their performance. We identify a remaining gap in correctly modeling teardown sequences across all sequential models.

\subsection{Downstream Evaluation}
\label{subsec:exp:tstr}

A primary use case of synthetic network data is the development of data-driven models for network traffic analysis such as flow classification.
For synthetic traffic to be a realistic replacement for real traffic, a flow classifier should have similar performance regardless of training on the real or synthetic flows.
For this experiment, we compare the performance of a classifier -- trained on either real or synthetic data -- on real test data (TSTR)~\cite{tstr}.
Due to the unbalanced class distribution in our datasets, which is a common problem in network traffic classification~\cite{survey-ml-flow-classification}, we report the Macro ROC AUC of the classifier on the datasets' test split.

Supervised training of a classifier requires features to identify patterns in and labels that should be predicted.
As features, we follow a common representation approach for flow classification~\cite{survey-ml-flow-classification} and extract aggregated flow statistics, namely: \textit{min/max/mean/standard deviation/median/sum number of payload bytes send/recv} (12 features).
As \textsc{FlowMamba} and \textsc{BN} generate IAT values, we also extracted timing features (\textit{min/max/mean/standard deviation/median IAT send/recv}, 10 features) and report results for feature sets including and excluding timing features.
Following~\cite{netdiffusion, netssm}, we obtain a total of 11 dataset variants with synthetic-to-real mixing rates from 0\% (only real flows) to 100\% (only synthetic flows).
We train a {\bf Random Forest} classifier, which is commonly used for flow classification~\cite{survey-ml-flow-classification}, using its \emph{sklearn}\footnote{\url{https://scikit-learn.org}} implementation with default parameters.

\begin{figure}[]
    \centering
    \begin{minipage}[t]{0.48\textwidth}
        \centering
        \resizebox{\linewidth}{!}{\begin{tikzpicture}
\begin{axis}[
    width=10cm, height=6.5cm,
    xlabel={Mixing rate (\%)},
    xmin=-0.05, xmax=1.05,
    ylabel={Macro ROC AUC},
    ymin=0.5, ymax=1.1,
    ytick={0.4,0.6,...,1.0},
    xticklabel style={/pgf/number format/fixed, /pgf/number format/fixed zerofill, /pgf/number format/precision=1},
    yticklabel style={/pgf/number format/fixed, /pgf/number format/fixed zerofill, /pgf/number format/precision=1},
    grid=major,
    grid style={dashed, gray!30},
    legend pos=south west,
    legend cell align=left,
    every axis plot/.append style={thick, mark size=2pt},
    table/col sep=comma,
]

    \addplot[orange, mark=o]
        table[x=mix_rate, y=score] {figures/tstr-scores/netdiffusion.iscx-non-vpn.csv};
    \addlegendentry{NetDiffusion}

    \addplot[brown, mark=o]
        table[x=mix_rate, y=score] {figures/tstr-scores/netssm.iscx-non-vpn.csv};
    \addlegendentry{NetSSM}

    \addplot[red, mark=o]
        table[x=mix_rate, y=score] {figures/tstr-scores/bayes.iscx-non-vpn.csv};
    \addlegendentry{Bayes}

    \addplot[red, mark=triangle]
        table[x=mix_rate, y=score] {figures/tstr-scores/bayes.iscx-non-vpn.w_timing.csv};
    \addlegendentry{Bayes (w/ timing)}

    \addplot[blue, mark=o]
        table[x=mix_rate, y=score] {figures/tstr-scores/flowmamba.iscx-non-vpn.csv};
    \addlegendentry{FlowMamba}

    \addplot[blue, mark=triangle]
        table[x=mix_rate, y=score] {figures/tstr-scores/flowmamba.iscx-non-vpn.w_timing.csv};
    \addlegendentry{FlowMamba (w/ timing)}

\end{axis}
\end{tikzpicture}}
    \end{minipage}%
    \hfill%
    \begin{minipage}[t]{0.48\textwidth}
        \centering
        \resizebox{\linewidth}{!}{\begin{tikzpicture}
\begin{axis}[
    width=10cm, height=6.5cm,
    xlabel={Mixing rate (\%)},
    xmin=-0.05, xmax=1.05,
    ylabel={Macro ROC AUC},
    ymin=0.5, ymax=1.1,
    ytick={0.4,0.6,...,1.0},
    xticklabel style={/pgf/number format/fixed, /pgf/number format/fixed zerofill, /pgf/number format/precision=1},
    yticklabel style={/pgf/number format/fixed, /pgf/number format/fixed zerofill, /pgf/number format/precision=1},
    grid=major,
    grid style={dashed, gray!30},
    legend pos=south west,
    legend cell align=left,
    every axis plot/.append style={thick, mark size=2pt},
    table/col sep=comma,
]

    \addplot[orange, mark=o]
        table[x=mix_rate, y=score] {figures/tstr-scores/netdiffusion.cic-ids-2017.csv};

    \addplot[brown, mark=o]
        table[x=mix_rate, y=score] {figures/tstr-scores/netssm.cic-ids-2017.csv};

    \addplot[red, mark=o]
        table[x=mix_rate, y=score] {figures/tstr-scores/bayes.cic-ids-2017.csv};

    \addplot[red, mark=triangle]
        table[x=mix_rate, y=score] {figures/tstr-scores/bayes.cic-ids-2017.w_timing.csv};

    \addplot[blue, mark=o]
        table[x=mix_rate, y=score] {figures/tstr-scores/flowmamba.cic-ids-2017.csv};

    \addplot[blue, mark=triangle]
        table[x=mix_rate, y=score] {figures/tstr-scores/flowmamba.cic-ids-2017.w_timing.csv};

\end{axis}
\end{tikzpicture}}
    \end{minipage}
    \caption{{\bf Macro ROC AUC of Random Forest flow classifier trained real-only to synthetic-only flows for ISCX-VPN (left) and CIC-IDS-2017 (right)}. \textsc{FlowMamba} and \textsc{NetSSM} outperform the other baselines across all mixing rates on \textit{CIC-IDS-2017}. \textsc{FlowMamba} ROC AUC drops slightly on \textit{ISCX-VPN}.}
    \label{fig:tstr-mix}
\end{figure}
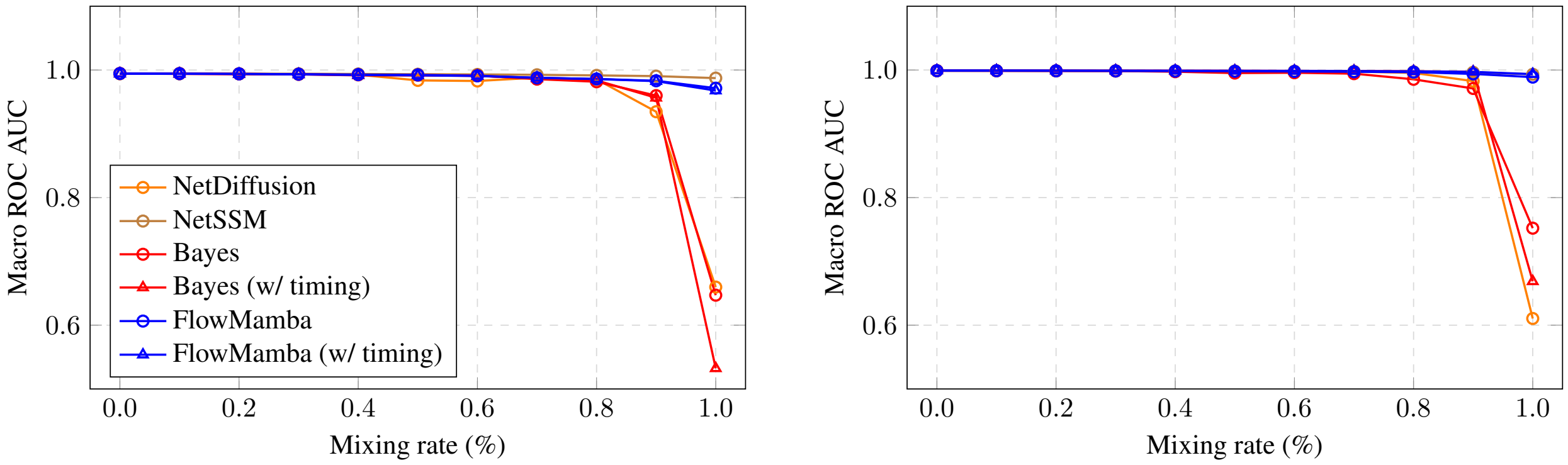

\paragraph{Results.}
The results in Figure~\ref{fig:tstr-mix} show that for all datasets, the classifier's performance stays mostly constant for mixing rates up to around $80\%$, i.e., only $20\%$ of flows from the real distribution are available.
At higher mixing rates, the performance of \textsc{BN} and \textsc{NetDiffusion} degrades: For a mixing rate of $90\%$, the classifier's ROC AUC drops from $0.98+$ to $0.96$ / $0.93$ for the \textit{ISCX-VPN} dataset.
However, when only training synthetic flows, their performance drops significantly to $0.65$ / $0.66$ (\textit{ISCX-VPN}) and $0.75$ / $0.61$ (\textit{CIC-IDS-2017}).
Synthetic flows from \textsc{FlowMamba} and \textit{NetSSM} do show no or only minimal decline in classifier performance, regardless of the mixing rate: On the \textit{CIC-IDS-2017} dataset, the ROC AUC score is constant above $0.99$ for both classifiers. For \textit{ISCX-VPN}, \textsc{NetSSM}'s synthetic flows lead to a score of $0.99$, while for \textsc{FlowMamba} the performance drops slightly from $0.98$ at $90\%$ mixing to $0.97$ at $100\%$ synthetic flows. For the larger \textit{CIC-IDS-2017} dataset, the classifier's performance remains at $0.99$ for both classifiers for all mixing rates.

We found that adding timing features did not affect the classification performance for \textsc{FlowMamba}, and negatively influenced the classifier for \textsc{BN}.
As \textsc{BN} struggles to represent the real IAT distribution (Section~\ref{subsec:exp:statistics}), the drop in performance is likely due to introduced noise.

\subsection{Expert Discrimination Test}
\label{subsec:exp:disc}

In the previous experiments, we performed automatic evaluation of the synthetic traffic.
However, network traffic is complex, and subtle behavioral differences may be ignored by the downstream models evaluated in the last section.
For example, the IAT between the SYN-ACK and handshake-completing ACK packet should be comparatively short.
Therefore, we conduct an expert discrimination test, in which human network experts manually inspect the generated traffic.

\paragraph{Participants and Procedure.}
We asked two network experts (\textit{Expert 1} with 9 years and \textit{Expert 2} with 26 years of professional experience in computer networks) to rate PCAP files--each containing a single flow--as either \emph{generated}, \emph{likely generated}, \emph{likely real}, or \emph{real}. Additionally, they can leave a comment explaining their decision.
We evaluated two setups: In the first setup, the packet timestamps are discarded, so the experts annotate the flows based on packet size information and flags. In the second setup, the provided PCAPs include packet timestamps.

\begin{figure}[t]
\centering
    \begin{tikzpicture}
\begin{groupplot}[
    group style={
        group size=4 by 1,
        horizontal sep=0.5cm,
        yticklabels at=edge left,
    },
    ybar,
    width=0.3\textwidth,
    height=4.4cm,
    ymin=0, ymax=1,
    symbolic x coords={Real, Likely Real, Likely Gen., Gen.},
    xtick=data,
    x tick label style={rotate=45, anchor=east, font=\small},
    enlarge x limits=0.15,
    ymajorgrids=true,
    grid style=dashed,
]

\nextgroupplot[
    ylabel={\% of annotated flows},
    xlabel={a) \textbf{Expert 1, NT}},
]

\addplot+[bar width=5pt] coordinates {
    (Real,0.34)
    (Likely Real,0.66)
    (Likely Gen.,0)
    (Gen.,0)
};

\addplot+[bar width=5pt] coordinates {
    (Real,0)
    (Likely Real,0.64)
    (Likely Gen.,0.18)
    (Gen.,0.18)
};

\nextgroupplot[xlabel={b) \textbf{Expert 2, NT}}]
\addplot+[bar width=5pt] coordinates {
    (Real,0.84)
    (Likely Real,0.06)
    (Likely Gen.,0.02)
    (Gen.,0.08)
};

\addplot+[bar width=5pt] coordinates {
    (Real,0.46)
    (Likely Real,0.06)
    (Likely Gen.,0.28)
    (Gen.,0.2)
};

\addplot+[bar width=5pt] coordinates {
    (Real,0.74)
    (Likely Real,0.06)
    (Likely Gen.,0)
    (Gen.,0.2)
};
\label{plot:netssm}

\nextgroupplot[xlabel={c) \textbf{Expert 1, WT}}]
\addplot+[bar width=5pt] coordinates {
    (Real,0.36)
    (Likely Real,0.64)
    (Likely Gen.,0)
    (Gen.,0)
};

\addplot+[bar width=5pt] coordinates {
    (Real,0)
    (Likely Real,0.62)
    (Likely Gen.,0.14)
    (Gen.,0.24)
};

\nextgroupplot[
    xlabel={d) \textbf{Expert 2, WT}},
    legend style={at={(0.98,0.98)}, anchor=north east, draw=none, font=\footnotesize},
]
\addplot+[bar width=5pt] coordinates {
    (Real,0.92)
    (Likely Real,0.06)
    (Likely Gen.,0)
    (Gen.,0.02)
};

\addplot+[bar width=5pt] coordinates {
    (Real,0.4)
    (Likely Real,0.06)
    (Likely Gen.,0.36)
    (Gen.,0.18)
};

\addlegendimage{/pgfplots/refstyle=plot:netssm}

\legend{Real, FlowMamba, NetSSM}

\end{groupplot}
\end{tikzpicture}
\caption{{\bf Expert discrimination test annotations for the setup with timing (WT) and without timing (NT).} On average, both experts rated $49\%$+ of \textsc{FlowMamba}'s synthetic flows as (likely) real.}
\label{fig:discrimination}
\end{figure}
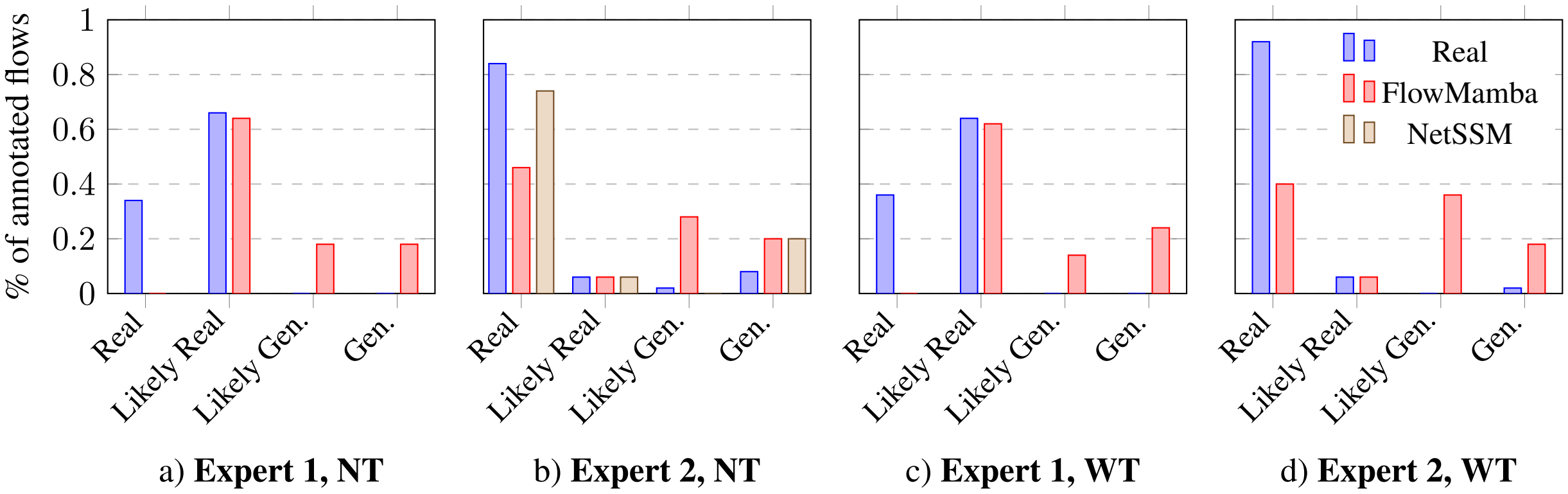

Each PCAP is either an actual flow capture from the dataset or generated.
The PCAPs are presented in a randomized order, and the experts are not told whether a sample is real or synthetic.
During the test, the experts are allowed to use the network analysis tools they commonly work with, such as Wireshark\footnote{\url{https://www.wireshark.org/}}, but no AI. 

\paragraph{Setup.}
To obtain the our test's PCAPs, we train new generator models on the merged dataset (ISCX-VPN-2016 and CIC-IDS-2017) and select 50 PCAPs as our set of real flow.
Due to the imbalanced class distribution, we select 10 PCAPs for flow classes with higher frequency (\textit{HTTP}, \textit{TLS}, \textit{SSH}, \textit{FTP}) and 5 PCAPs for each less frequent class (\textit{DCERPC} and \textit{STUN}), drawing equally from both datasets where possible.
For each real PCAP, we obtain synthetic versions by using the first packet to seed the generation of the model.
Since \textsc{FlowMamba} does not generate all header fields, we \emph{normalize} all packets, both real and synthetic, by removing fields that are neither generated nor heuristically derivable.
The experts have been informed about the packet truncation and preprocessing steps.

As the discrimination test requires significant time investment, we could not evaluate all generators.
Thus, \textit{Expert 1 and 2} annotated a total of 200 PCAPs of real and synthetic flows generated by \textsc{FlowMamba} (50 real and 50 generated flows, with and without timing).
Additionally, for \textit{Expert 2} we also included 50 flows generated by \textsc{NetSSM} in the setup without timing (NetSSM does not generate packet timings).
Note that the PCAPs annotated in the two setups are disjoint.

\paragraph{Results.}
We report the annotation results in Figure~\ref{fig:discrimination}.
The results were largely consistent across the two setups. 
Most real flows were reliably identified by both experts as (\textit{likely}) \textit{real}.
Misclassifications mostly occurred for anomalous teardown patterns: \textit{packets after RST}, \textit{data after own FIN}, and \textit{triple FIN}.

For \textsc{FlowMamba}, on average, the experts annotated the flows as (\textit{likely}) \textit{real} in $63\%$ and $49\%$ of cases, with similar rates in both setups.
Detected anomalies again include the teardown patterns.
Additionally, they named {\it missing handshakes} (also possible in real data), \textit{short flows without FIN/RST}, \textit{unrealistic TLS ClientKeyExchange sizes}, and \textit{varying FTP server response sizes} (an architecture limitation discussed in Section~\ref{subsec:exp:statistics}).
Experts also flagged \textit{PSH without payload} (present in 22 packets in the real training data) and \textit{payload in pure ACK packets} (absent in real data).
An explanation for the latter might be the decoding step of our model, that samples each feature independently, i.e., the flags are obtained separately to the payload size.
Anomalies due to packet-timings were only reported once due to a {\it high handshake RTT compared to the rest of the flow}.
Meanwhile, Expert 2 annotated $80\%$ of \textsc{NetSSM}'s as (\textit{likely}) \textit{real}. Observed anomalies again include the teardown patterns as well as one case of a \textit{client-side SYN-ACK}.

Overall, the reported teardown anomalies align with our state compliance checks in Section~\ref{subsec:exp:domain-checks}.
However, for future evaluations, these qualitative insights suggest extending automated evaluations to include timing checks and application-layer specific rules, such as TLS and FTP payload sizes.

\subsection{Training and Inference Time}
\label{subsec:exp:compute}

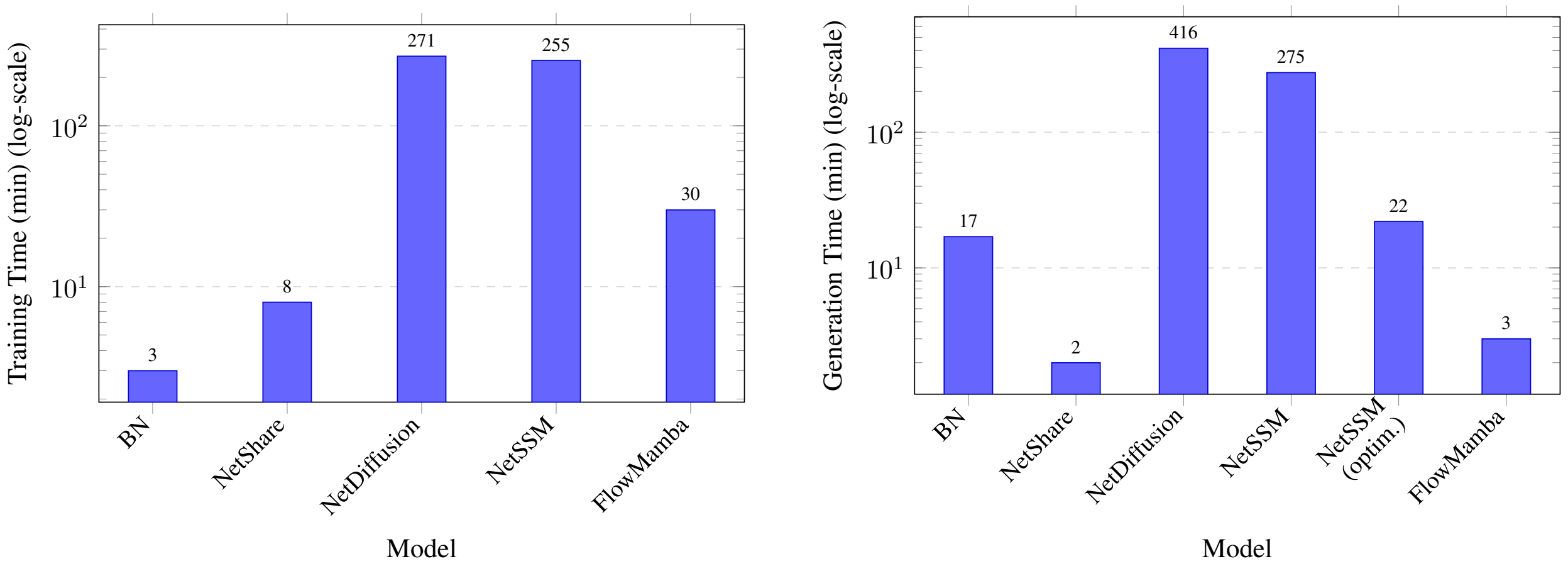
\begin{figure}[t]
    \centering
    \begin{minipage}[t]{0.48\textwidth}
        \centering
        \resizebox{\linewidth}{!}{\begin{tikzpicture}
\pgfplotstableset{col sep=comma}

\begin{axis}[
    ybar,
    ymode=log,
    log origin=infty,
    width=10cm, height=6.5cm,
    bar width=18pt,
    xtick=data,
    xticklabels from table={figures/computation/times.training.csv}{model},
    x tick label style={rotate=45, anchor=east, font=\small},
    enlarge x limits=0.1,
    ylabel={Training Time (min) (log-scale)},
    xlabel={Model},
    ymajorgrids=true,
    grid style={dashed, gray!30},
    nodes near coords,
    point meta=explicit symbolic,
    nodes near coords style={font=\scriptsize, above},
]
\addplot[fill=blue!60, draw=blue!80!black]
    table[x expr=\coordindex, y=time, meta=time]{figures/computation/times.training.csv};
\end{axis}
\end{tikzpicture}}
    \end{minipage}%
    \hfill%
    \begin{minipage}[t]{0.48\textwidth}
        \centering
        \resizebox{\linewidth}{!}{\begin{tikzpicture}
\pgfplotstableset{col sep=comma}

\begin{axis}[
    ybar,
    ymode=log,
    log origin=infty,
    width=10cm, height=6.5cm,
    bar width=18pt,
    xtick=data,
    xticklabels from table={figures/computation/times.generation.csv}{model},
    x tick label style={rotate=45, anchor=east, font=\small, text width=1.6cm, align=right},
    enlarge x limits=0.1,
    ylabel={Generation Time (min) (log-scale)},
    xlabel={Model},
    ymajorgrids=true,
    grid style={dashed, gray!30},
    nodes near coords,
    point meta=explicit symbolic,
    nodes near coords style={font=\scriptsize, above},
]
\addplot[fill=blue!60, draw=blue!80!black]
    table[x expr=\coordindex, y=time, meta=time]{figures/computation/times.generation.csv};
\end{axis}
\end{tikzpicture}}
    \end{minipage}
    \caption{{\bf GPU minutes for training (left) and generation (right) of 2288 flows (ISCX-VPN).}}
    \label{fig:computation-cost}
\end{figure}

Operational networks frequently process massive volumes of flows over short intervals, while constantly evolving applications and traffic patterns can make periodic re-training and re-generation necessary.
Thus, computational efficiency is a critical requirement for practical traffic generators.
We report the GPU~\footnote{Since \textit{BN} does not use a GPU, we report its CPU minutes instead.} minutes for training and generation on the \textit{ISCX-VPN} dataset in Figure~\ref{fig:computation-cost}.
Note that the number of flows in the dataset (around $2$k) is only a fraction of flows found in realistic environments in a day.
We exclude the time required for post-processing, which is especially significant for \textsc{NetDiffusion}, as the generated pictures need to be converted back to packets.

The GPU time vastly depends on the batch size, i.e., how many samples can be processed in parallel.
For auto-regressive models, the generated sequence length equals the length of the longest sample in the batch.
Thus, a higher batch size does not imply a more efficient generation in general.
During inference, we use a batch size of $128$ for \textsc{FlowMamba} and \textsc{NetSSM}. To have a fair comparison, we optimized \textsc{NetSSM}'s code to support batch sizes $>1$ and group flows of similar lengths together. We report the GPU times for both the official and optimized versions.
For \textsc{NetShare}, we use its default parameter.
\textsc{NetDiffusion} generates a static picture size of $16$, which is highest batch size that fits on our GPU.

\paragraph{Training Time.}
Here, the cost of raw packet bit/byte generators becomes clear, as training requires multiple hours for \textsc{NetDiffusion} ($271$ min) and \textsc{NetSSM} ($255$ min).
The packet-attribute generators, on the other hand, only require a few minutes (\textsc{NetShare}: $8$ min and \textsc{BN} $3$ min).
\textsc{FlowMamba} has a training time $30$ min, and thus, has the longest training time of the packet-attribute generators. However, as the presented in the previous experiments, its generation quality is also higher.

\paragraph{Generation Time.}
At generation time, the state-space architecture of \textsc{NetSSM} and \textsc{FlowMamba} allows generating of long sequences without increasing computational complexity.
In combination with a higher batch size, \textsc{NetSSM} (optimized) requires significantly less time compared to \textsc{NetDiffusion} ($22$ min to $416$ min).
\textsc{BN} is slightly faster ($16$ min), while \textsc{FlowMamba} and \textsc{NetShare} require the least amount of time ($3$ and $2$ min).

\section{Discussion, Limitations, and Future Work}
\paragraph{Teardown Sequences.}
Our domain checks and expert discrimination tests revealed that current generators struggle to reliably model TCP teardown sequences.
Future work could address this by exploring alternative decoding strategies or experimenting with attention, though the latter introduces time complexity challenges for longer sequences.
Furthermore, we note that the best-performing generators require the target number of packets to be specified at generation time.

\paragraph{Topology Synthesis.}
Individual flow synthesis is only one step toward generating truly safe, shareable network traffic.
While \textsc{FlowMamba} takes an important step by omitting endpoint identifiers, developing data-driven networking solutions beyond independent flow classification might require the additional synthesis of network topologies.
Integrating FlowMamba with a realistic, synthetic network topology generator is a promising direction for future research.

\paragraph{Traffic Diversity.}
Our current evaluation is restricted to TCP traffic across two datasets. Future work should evaluate the generalizability of our approach across a broader, more diverse range of network environments and examine its performance on synthesizing non-TCP protocols (e.g., UDP, ICMP).

\section{Conclusion}
In this paper, we presented \textsc{FlowMamba}, an efficient machine learning model for synthesizing network flows at the packet-attribute level.
Designed with privacy and flexibility in mind, \textsc{FlowMamba} neither trains on nor generates node identifiers, requiring only the target packet count and payload size at generation time.
This design keeps the model agnostic to specific endpoints and provides an inherent layer of privacy protection in case of leaked models.

Our experiments show that \textsc{FlowMamba} closely mirrors real traffic, matching state-of-the-art statistical similarity while being the first packet-attribute generator to achieve high flag-level TCP state compliance without rule-based enforcement or post-processing.
When used to train downstream flow classifiers, our synthetic data yields a Macro ROC AUC equal to or within $0.02$ of — the current state-of-the-art -- while achieving an $8.5\times$ speedup in training and a $7\times$ in inference.
Finally, in a qualitative discrimination test, two domain experts annotated $63\%$ and $49\%$ of our synthetic flows as (likely) real.
Insights from this test also highlighted new protocol-specific and timing-related evaluation rules to guide future research in synthetic traffic generation.

\section*{Ethics Statement}
All experiments in this study were conducted using publicly available, established network traffic datasets. While {\sc FlowMamba} is designed for sharing of privacy-preserving data, the model might require further privacy-specific evaluations that were out of scope in this paper.
Our discrimination test involved human expert inspecting the flows. All participants took part voluntarily and could withdraw at any time.
No personal information was collected beyond the expert's years of experience.

\section*{AI Usage Disclosure}
This research was conducted using generative AI in the following way: LLMs were utilized--based on our intuition and plan--to shape the research plan, identify possible related work, and advice on architecture choices and the evaluation protocol. Further, LLMs were used to improve formulations and grammar of this paper. Coding agents as well as AI-powered code-completion supported the implementation of the artifact. However, no coding agents were involved in the execution of the experiments or creation of tables/figures presented in the paper. We used the following models: Claude Opus 5.5 (coding, writing, research, planning), Github Copilot (code completion), Gemini 4 Neon/Carbon (writing), Perplexity Sonar Pro (research).
All output was critically reviewed by us.

\section*{Acknowledgement}
This project was funded by German Federal Ministry of Research, Technology, and Space (BMFTR), Program ``KI4KMU'', Project ``FlowLens'' (ID: 16IS24017B).

\newpage

\bibliographystyle{plain}
\bibliography{bib}

\newpage
\appendix

\section{Datasets}
\label{appendix:datasets}

The \textbf{ISCX-VPN-2016} dataset~\cite{iscx-vpn} was captured in a laboratory environment at the Canadian Institute for Cybersecurity.
It contains traffic of two users interacting with applications and services from diverse categories: web browsing, email, chat (e.g., Facebook, Hangouts, Skype), Streaming (Youtube, Vimeo), File Transfer (Skype), VoIP, and peer-to-peer P2P.
While the dataset contains traffic captured both using a VPN service and over regular connections without a VPN, we only utilize the TCP flows of the non-VPN traffic for our experiments.

The \textbf{CIC-IDS-2017} dataset~\cite{cic-ids-2017} is a intrusion detection datasets, containing both benign and attack traffic.
It was captured in a laboratory network with multiple devices.
Benign background traffic was generated using scripts that simulate human behavior based on profiles extracted from 25 real users.
Since our work focuses on synthesizing benign network traffic, we only use flows captured on Monday, which is free from attacks.
To mitigate unwanted capturing artifacts, we follow~\cite{cic-ids-2017-problems} and filter duplicate packets and order packets based on their timestamp instead of the position in the capture file.

The number of flows of each dataset after preprocessing and splitting are presented in Table~\ref{tab:dataset-stats}.

\begin{table}[h]
\centering
\caption{Overview of dataset statistics and flow classes after preprocessing.}
\label{tab:dataset-stats}
\resizebox{.9\textwidth}{!}{%
    \begin{tabular}{@{}lcrrl@{}}
\toprule
\multicolumn{1}{c}{\multirow{2}{*}{\textsc{Dataset}}} &
  \multicolumn{3}{c}{\textsc{\# Flows}} &
    \multicolumn{1}{c}{\multirow{2}{*}{\textsc{Flow Classes}}} \\ \cmidrule(lr){2-4}
\multicolumn{1}{c}{} &
  \multicolumn{1}{c}{\textsc{Train}} &
  \multicolumn{1}{c}{\textsc{Validation}} &
  \multicolumn{1}{c}{\textsc{Test}} &
   \\ \midrule
ISCX-VPN~\cite{iscx-vpn} {\it (non-VPN)}    & 2288  & 573   & 716   & {\it HTTP, TLS, SSH, STUN } \\
CIC-IDS-2017~\cite{cic-ids-2017} {\it (Monday)} & 77932 & 19484 & 24355 & {\it HTTP, TLS, SSH, DCERPC, FTP} \\ \bottomrule
\end{tabular}%

}
\end{table}

\section{Architecture Details}

\subsection{Model Hyperparameters}
\label{appendix:hyperparams-fm}
\textbf{Input}: {\it payload size}: MLP dims: $1 \rightarrow 64 \text{ (hidden)} \rightarrow 128$. {\it IATs}: MLP dims: $1 \rightarrow 32 \rightarrow 16$. {\it Directions}: Embedding dim: $8$. {Tcp flags}: Embedding dim: $8$. {\it Remaining packets}: MLP dims: $1 \rightarrow 16$. {\it Remaining payload bytes}: MLP dims: $1 \rightarrow 4 \rightarrow 4$. {\it Flow label}: Embedding dim: $8$. {\it Input embedding / Packet embedding / Flow embedding}: Embedding dim: $1024$.
\textbf{Backbone} (Mamba2): $4$ layers, system state dim: $256$, hidden state dim: $1024$. {\bf Decoders}: {\it Payload size}: Mixture components: $8$, MLP hidden dim: $8$. {\it IATs}: Mixture components: $8$, MLP hidden dims: $32 \rightarrow 32$. {\it Directions}: MLP hidden dims: $128$. {\it TCP flags}: MLP hidden dims: $256$. {\it Remaining packets}: MLP hidden dims: $128 \rightarrow 32$. {\it Remaining payload bytes}: MLP hidden dims: $128 \rightarrow 64$.
All decoder heads use a dropout of $10\%$ during training.

\subsection{Baseline Hyperparameters}
\label{appendix:hyperparams-rw}
For the BN-based generator, we discretize payload sizes, remaining packets and bytes features into up to \(10\) quantile-based bins, with an additional bin for zero.
For inter-arrival times, we instead use power-of-two bin boundaries from \(1\) to \(65{,}536\), also reserving a separate bin for zero.
We learn the network structure using hill-climbing search with the K2 score in \texttt{pgmpy}, allowing up to \(10^6\) iterations and a maximum in-degree of \(7\).
The conditional probability tables are fitted using maximum likelihood estimation.

The generators \textsc{NetShare} and \textsc{NetSSM} are trained based on the hyperparameters specified in their original papers and using their public implementations.
As \textsc{NetDiffusion} does not report hyperparameters, we fine-tuned the model on our datasets using a batch size of $4$ and a learning rate of $5e-5$ and evaluate the model after every $1$k steps.
We train the model until the validation loss converges.
For the \textit{ISCX-Non-VPN} and \textit{CIC-IDS-2017} datasets, this was after roughly $5$k and $50$k steps.
An extensive hyperparameter sweep was not feasible due to high computational cost and training time.

\section{Additional Experiments}

\subsection{Endpoint Representation}
\label{appendix:exp:node-rep}

In this ablation we investigate the effect of different methods to provide endpoint details to \textsc{FlowMamba}.
As the endpoints in a bi-directional flow are static, the different methods are utilized to add to the {\bf conditioning embedding} (Section ~\ref{subsubsec:embedding}).
We examine four different variants:

\begin{itemize}
    \item {\bf No identifiers}: The model does not rely on any endpoint information. The conditioning embedding only depends on the flow class. This is the default setting used throught our main experiments.
    \item {\bf Node class embeddings}: Similar to a flow class describing the type of flow, node classes are introduced. The communicating endpoints are represented based on node classes, which could be, for example, Web-Server or Working-Station. As we do not have details about the nodes in our datasets, the node classes in this experiment are a combination of the flow class (e.g., SSH), and whether the endpoint acts as a server or client, i.e., SSH-Client. Note that a node can have more than one class. In that case, we add the node's embeddings. The conditioning embedding is obtained by concatenating the flow class embedding and node embeddings, and projecting them using a single linear layer--similar to the packet embedding.
    \item {\bf IP + Port Embedding (Server)}: We embed IPs and ports of the flow's server endpoint.
    To embed the IP (IPv4), we split the address into its octets. Similar to node classes, we learn individual embedding matrices for each octet during training, which is then used to map the octet to an embedding.
    The individual octet embeddings are then combined into a final IP embedding using a projected network.
    To embed the port, we also learn an embedding matrix during training. For service ports / well-known ports (0-1023), the embedding matrix has individual entries. For the remaining port ranges (registered ports: 1024-49151 and dynamic ports: 49152-65535), we use a single entry in our embedding matrix. Thus, the port embedding matrix holds 1026 entries.
    Similar to the node class variant, the conditioning embedding is obtained by projection of the concatenation of the flow class embedding with the IP and port embeddings.
    \item {\bf IP + Port Embedding (Server + Client)}: Here, embeddings are obtained for the IP and ports of both communicating endpoints. The embedding matrices are shared between the client and server. The conditioning embedding is the projection of the flow class and of the two IP and two port embeddings.
\end{itemize}

We follow the experiment setup previously described in Section~\ref{subsec:exp:setup}): For each generator variant, we train $5$ models with different seeds. The generators are then applied to obtain a synthetic flow for each real flow in the datasets.
The results for the statistical evaluations are presented in Tables~\ref{appendix:tab:statistics.traffic} and~\ref{appendix:tab:statistics.packet}, the TCP state compliance checks are presented in Table~\ref{appendix:tab:domain}, and the downstream utility evaluation (TSTR) in Table~\ref{appendix:tab:tstr}.
The different evaluations all report either no or only little difference ($\pm 0.04$) to our default setting without using node / endpoint information.

\begin{table}[]
\centering
\caption{Statistical evaluation of traffic-level attributes of \textsc{FlowMamba} with different endpoint embedding variants. {\bf Bold} cells mark the scores closest to the real distribution.}
\resizebox{\textwidth}{!}{
    
\begin{tabular}{@{}lrrrrrrr@{}}
\toprule
\multicolumn{1}{c}{\multirow{2}{*}{\textbf{Model}}} &
  \multicolumn{2}{c}{\textbf{Flow Length}} &
  \multicolumn{2}{c}{\textbf{Total Payload}} &
  \multicolumn{2}{c}{\textbf{Duration}} &
  \multicolumn{1}{c}{\textbf{Directionality}} \\ \cmidrule(lr){2-3} \cmidrule(lr){4-5} \cmidrule(lr){6-7} \cmidrule(l){8-8} 
\multicolumn{1}{c}{} &
  \multicolumn{1}{c}{\textbf{JSD}} &
  \multicolumn{1}{c}{\textbf{EMD}} &
  \multicolumn{1}{c}{\textbf{JSD}} &
  \multicolumn{1}{c}{\textbf{EMD}} &
  \multicolumn{1}{c}{\textbf{JSD}} &
  \multicolumn{1}{c}{\textbf{EMD}} &
  \multicolumn{1}{c}{$\Delta$ ($\text{synt} - \text{real}$)} \\ \midrule
\textbf{ISCX-VPN} \\ \midrule
\textsc{FlowMamba} \\
\ \ \ No Identifiers    & {\bf 0.00 ± 0.00} & {\bf 0.00 ± 0.00} & {\bf 0.01 ± 0.00} & {\bf 0.00 ± 0.00} & 0.02 ± 0.00 & {\bf 0.01 ± 0.01} & 0.01 ± 0.00 \\
\ \ \ Node Emb.    & {\bf 0.00 ± 0.00} & {\bf 0.00 ± 0.00} & {\bf 0.01 ± 0.00} & {\bf 0.00 ± 0.00} & 0.02 ± 0.00 & {\bf 0.01 ± 0.00} & 0.01 ± 0.00 \\
\ \ \ IP + Port Emb. (Server)    & {\bf 0.00 ± 0.00} & {\bf 0.00 ± 0.00} & {\bf 0.01 ± 0.00} & {\bf 0.00 ± 0.00} & {\bf 0.01 ± 0.00} & {\bf 0.01 ± 0.00} & {\bf 0.00 ± 0.01} \\
\ \ \ IP + Port Emb. (Server \& Client)    & {\bf 0.00 ± 0.00} & {\bf 0.00 ± 0.00} & {\bf 0.01 ± 0.00} & {\bf 0.00 ± 0.00} & 0.02 ± 0.00 & {\bf 0.01 ± 0.00} & {\bf 0.00 ± 0.00} \\

\midrule
\textbf{CIC-IDS-2017} \\
\midrule
\textsc{FlowMamba} \\
\ \ \ No Identifiers    & {\bf 0.00 ± 0.00} & {\bf 0.00 ± 0.00} & {\bf 0.00 ± 0.00} & {\bf 0.00 ± 0.00} & 0.03 ± 0.01 & 0.03 ± 0.01 & -0.02 ± 0.00 \\
\ \ \ Node Emb.    & {\bf 0.00 ± 0.00} & {\bf 0.00 ± 0.00} & {\bf 0.00 ± 0.00} & {\bf 0.00 ± 0.00} & 0.03 ± 0.01 & 0.03 ± 0.01 & -0.02 ± 0.01 \\
\ \ \ IP + Port Emb. (Server)    & {\bf 0.00 ± 0.00} & {\bf 0.00 ± 0.00} & {\bf 0.00 ± 0.00} & {\bf 0.00 ± 0.00} & 0.03 ± 0.03 & 0.03 ± 0.02 & {\bf -0.01 ± 0.00} \\
\ \ \ IP + Port Emb. (Server \& Client)    & {\bf 0.00 ± 0.00} & {\bf 0.00 ± 0.00} & {\bf 0.00 ± 0.00} & {\bf 0.00 ± 0.00} & {\bf 0.02 ± 0.01} & {\bf 0.02 ± 0.01} & {\bf -0.01 ± 0.00} \\ \bottomrule
\end{tabular}%
}
\label{appendix:tab:statistics.traffic}
\end{table}

\begin{table}[]
\centering
\caption{Statistical evaluation of packet-level attributes of \textsc{FlowMamba} with different endpoint embedding variants. {\bf Bold} cells mark the scores closest to the real distribution.}
\resizebox{\textwidth}{!}{
    \begin{tabular}{@{}lrrrrrrrr@{}}
\toprule
\multicolumn{1}{c}{\multirow{2}{*}{\textbf{Model}}} &
  \multicolumn{3}{c}{\textbf{Payload Size}} &
  \multicolumn{2}{c}{\textbf{IAT}} &
  \multicolumn{2}{c}{\textbf{Flags}} &
  \multicolumn{1}{c}{\textbf{Direction}} \\ \cmidrule(lr){2-4} \cmidrule(lr){5-6} \cmidrule(lr){7-8} \cmidrule(l){9-9} 
\multicolumn{1}{c}{} &
  \multicolumn{1}{c}{\textbf{JSD ($\le 1460$)}} &
  \multicolumn{1}{c}{\textbf{JSD ($> 1460$)}} &
  \multicolumn{1}{c}{\textbf{EMD}} &
  \multicolumn{1}{c}{\textbf{JSD}} &
  \multicolumn{1}{c}{\textbf{EMD}} &
  \multicolumn{1}{c}{\textbf{JSD}} &
  \multicolumn{1}{c}{\textbf{Unseen \%}} &
  \multicolumn{1}{c}{\textbf{$\Delta$} ($\text{synt} - \text{real}$)} \\ \midrule
\textbf{ISCX-VPN} \\ \midrule
{\sc FlowMamba} \\
\ \ \ No Identifiers & {\bf 0.22 ± 0.01} & {\bf 0.04 ± 0.02} & {\bf 0.01 ± 0.00} & {\bf 0.06 ± 0.01} & {\bf 0.01 ± 0.00} & {\bf 0.00 ± 0.00} & {\bf 0.00 ± 0.00} & 0.02 ± 0.02 \\
\ \ \ Node Emb. & 0.23 ± 0.01 & 0.07 ± 0.02 & {\bf 0.01 ± 0.00} & {\bf 0.06 ± 0.00} & {\bf 0.01 ± 0.00} & {\bf 0.00 ± 0.00} & {\bf 0.00 ± 0.00} & 0.01 ± 0.03 \\
\ \ \ IP + Port Emb. (Server)    & {\bf 0.22 ± 0.01} & 0.07 ± 0.02 & {\bf 0.01 ± 0.00} & {\bf 0.06 ± 0.01} & {\bf 0.01 ± 0.00} & {\bf 0.00 ± 0.00} & {\bf 0.00 ± 0.00} & 0.01 ± 0.03 \\
\ \ \ IP + Port Emb. (Server \& Client)    & 0.24 ± 0.00 & 0.08 ± 0.04 & {\bf 0.01 ± 0.00} & {\bf 0.06 ± 0.01} & {\bf 0.01 ± 0.01} & {\bf 0.00 ± 0.00} & {\bf 0.00 ± 0.00} & {\bf 0.00 ± 0.03} \\ \midrule

\textbf{CIC-IDS-2017} \\ \midrule
\textsc{FlowMamba} \\
\ \ \ No Identifiers & \textbf{0.17 ± 0.01} & 0.10 ± 0.02 & {\bf 0.01 ± 0.00} & 0.06 ± 0.04 & 0.02 ± 0.01 & {\bf 0.00 ± 0.00} & {\bf 0.00 ± 0.00} & -0.03 ± 0.01 \\
\ \ \ Node Emb. & 0.18 ± 0.01 & 0.08 ± 0.03 & {\bf 0.01 ± 0.00} & 0.08 ± 0.04 & 0.02 ± 0.01 & {\bf 0.00 ± 0.00} & {\bf 0.00 ± 0.00} & {\bf -0.02 ± 0.01} \\
\ \ \ IP + Port Emb. (Server)    & \textbf{0.17 ± 0.00} & 0.07 ± 0.02 & {\bf 0.01 ± 0.01} & 0.06 ± 0.05 & {\bf 0.01 ± 0.01} & {\bf 0.00 ± 0.00} & {\bf 0.00 ± 0.00} & {\bf -0.02 ± 0.00} \\
\ \ \ IP + Port Emb. (Server \& Client)    & \textbf{0.17 ± 0.01} & \textbf{0.06 ± 0.01} & {\bf 0.01 ± 0.00} & {\bf 0.05 ± 0.02} & {\bf 0.01 ± 0.00} & {\bf 0.00 ± 0.00} & {\bf 0.00 ± 0.00} & {\bf -0.02 ± 0.00} \\ \bottomrule
\end{tabular}%
}
\label{appendix:tab:statistics.packet}
\end{table}

\begin{table}[]
\centering
\caption{TSTR Macro ROC AUC for \textsc{FlowMamba} variants. {\bf Bold} cells mark the best (non-real) results.}
\resizebox{.7\textwidth}{!}{
    \begin{tabular}{@{}lrr@{}}
\toprule
\multicolumn{1}{c}{\multirow{2}{*}{\textbf{Data Source}}} & \multicolumn{1}{c}{\textbf{ISCX-VPN}}      & \multicolumn{1}{c}{\textbf{CIC-IDS-2017}}  \\ \cmidrule(l){2-3} 
\multicolumn{1}{c}{} & \multicolumn{1}{c}{\textbf{Macro ROC AUC} $\uparrow$} & \multicolumn{1}{c}{\textbf{Macro ROC AUC} $\uparrow$} \\ \midrule
Real  & 0.99 ± 0.00 & 1.00 ± 0.00 \\ \midrule
{\sc FlowMamba} \\
\rowcolor{gray!15} \ \ \ No Identifier & {\bf 0.97 ± 0.00} & {\bf 0.99 ± 0.01} \\
\ \ \ Node Emb. & {\bf 0.97 ± 0.00} & {\bf 0.99 ± 0.00} \\
\rowcolor{gray!15} \ \ \ IP + Port Emb. (Server)  & {\bf 0.97 ± 0.00} & {\bf 0.99 ± 0.01} \\
\ \ \ IP +. Port Emb. (Server \& Client) & {\bf 0.97 ± 0.01} & {\bf 0.99 ± 0.01} \\ \bottomrule
\end{tabular}
}
\label{appendix:tab:tstr}
\end{table}

\begin{table}[]
\centering
\caption{Accuracy of TCP domain checks for real traffic and difference between real and synthetic traffic of \textsc{FlowMamba} with different endpoint embedding variants. {\bf Bold} cells mark the scores closest to the real distribution.}
\resizebox{\textwidth}{!}{
    \begin{tabular}{lrrrrr}
\toprule
\multicolumn{1}{c}{\multirow{2}{*}{\textbf{Rule}}} &
  \multicolumn{1}{c}{\multirow{2}{*}{\textbf{Real}}} &
  \multicolumn{4}{c}{\textbf{Model Variant} ($\Delta$ real - synt)} \\ \cmidrule(l){3-6} 
 &
  \multicolumn{1}{c}{} &
  \multicolumn{1}{c}{\textbf{No Identifiers}} &
  \multicolumn{1}{c}{\textbf{Node Emb.}} &
  \multicolumn{1}{c}{\textbf{IP + Port Emb. (Server)}} &
  \multicolumn{1}{c}{\textbf{IP + Port Emb. (Server \& Client)}} \\ \midrule
{\bf ISCX-VPN}  \\ \midrule
\rowcolor{gray!15}  
No conflicting flags      & 1.00 & {\bf 0.00 ± 0.00} & {\bf 0.00 ± 0.00} & {\bf 0.00 ± 0.00} & {\bf 0.00 ± 0.00} \\
Valid handshake           & 0.76 & {\bf 0.00 ± 0.00} & {\bf 0.00 ± 0.00} & {\bf 0.00 ± 0.00} & {\bf 0.00 ± 0.00} \\
\rowcolor{gray!15}
No handshake out of order & 1.00 & {\bf 0.00 ± 0.00} & {\bf 0.00 ± 0.00} & {\bf 0.00 ± 0.00} & {\bf 0.00 ± 0.00} \\
No data before handshake  & 0.76 & {\bf 0.00 ± 0.00} & {\bf 0.00 ± 0.00} & {\bf 0.00 ± 0.00} & {\bf 0.00 ± 0.00} \\
\rowcolor{gray!15}
No SYN after handshake    & 0.99 & \textbf{0.00 ± 0.00} & {\bf 0.00 ± 0.00} & {\bf 0.00 ± 0.00} & 0.01 ± 0.00 \\
Graceful termination      & 0.51 & -0.27 ± 0.04 & {\bf -0.25 ± 0.02} & {\bf -0.25 ± 0.02} & {\bf -0.25 ± 0.02} \\
\rowcolor{gray!15}
Terminated                & 0.74 & -0.24 ± 0.04 & -0.24 ± 0.02 & {\bf -0.23 ± 0.01} & -0.24 ± 0.02 \\
No duplicate FIN          & 0.98 & {\bf -0.11 ± 0.03} & {\bf -0.11 ± 0.01} & {\bf -0.11 ± 0.01} & {\bf -0.11 ± 0.02} \\
\rowcolor{gray!15}
No data after own FIN     & 0.99 & {\bf -0.03 ± 0.01} & {\bf -0.03 ± 0.01} & {\bf -0.03 ± 0.01} & {\bf -0.03 ± 0.00} \\
No packet after own RST     & 0.98 & {\bf -0.02 ± 0.01} & {\bf -0.02 ± 0.01} & {\bf -0.02 ± 0.00} & {\bf -0.02 ± 0.01} \\

\midrule
{\bf CIC-IDS-2017}\\
\midrule

\rowcolor{gray!15}  
No conflicting flags      & 1.00 & {\bf 0.00 ± 0.00} & {\bf 0.00 ± 0.00} & {\bf 0.00 ± 0.00} & {\bf 0.00 ± 0.00} \\
Valid handshake           & 0.98 & {\bf 0.01 ± 0.00} & {\bf 0.01 ± 0.00} & {\bf 0.01 ± 0.00} & {\bf 0.01 ± 0.00} \\
\rowcolor{gray!15}
No handshake out of order & 0.99 & {\bf 0.01 ± 0.00} & {\bf 0.01 ± 0.00} & {\bf 0.01 ± 0.00} & {\bf 0.01 ± 0.00} \\
No data before handshake  & 0.98 & {\bf 0.01 ± 0.00} & {\bf 0.01 ± 0.00} & {\bf 0.01 ± 0.00} & {\bf 0.01 ± 0.00} \\

\rowcolor{gray!15}
No SYN after handshake    & 0.99 & {\bf 0.00 ± 0.00} & {\bf 0.00 ± 0.00} & {\bf 0.00 ± 0.00} & {\bf 0.00 ± 0.00} \\
Graceful termination      & 0.69 & -0.29 ± 0.03 & -0.29 ± 0.04 & {\bf -0.28 ± 0.03} & -0.29 ± 0.03 \\
\rowcolor{gray!15}
Terminated                & 0.98 & -0.21 ± 0.06 & -0.20 ± 0.04 & {\bf -0.18 ± 0.01} & -0.19 ± 0.05 \\
No duplicate FIN          & 0.90 & {\bf 0.00 ± 0.02} & {\bf 0.00 ± 0.01} & -0.02 ± 0.02 & -0.02 ± 0.01 \\
\rowcolor{gray!15}
No data after own FIN     & 1.00 & {\bf -0.03 ± 0.00} & {\bf -0.03 ± 0.00} & {\bf -0.03 ± 0.01} & {\bf -0.03 ± 0.01} \\
No packet after own RST     & 1.00 & -0.04 ± 0.01 & -0.04 ± 0.00 & -0.04 ± 0.01 & {\bf -0.03 ± 0.00} \\ \bottomrule
\end{tabular}%
}
\label{appendix:tab:domain}
\end{table}

\end{document}